\documentclass[10pt,a4paper]{article}

\usepackage[a4paper,left=20mm,right=20mm,top=20mm,bottom=22mm]{geometry}
\usepackage{newtxtext,newtxmath}
\usepackage{mathtools,bm}
\usepackage{graphicx}
\usepackage{float}
\usepackage{booktabs}
\usepackage{cite}
\usepackage{setspace}
\usepackage{microtype}
\usepackage{hyperref}
\usepackage{url}

\hypersetup{
  colorlinks=true,
  linkcolor=blue,
  citecolor=blue,
  urlcolor=blue
}
\graphicspath{{figures/}}
\allowdisplaybreaks[2]

\newcommand{\dd}{\mathrm{d}}
\newcommand{\ii}{\mathrm{i}}
\newcommand{\ee}{\mathrm{e}}
\newcommand{\tr}{\operatorname{Tr}}
\newcommand{\loc}{\mathrm{loc}}
\newcommand{\nl}{\mathrm{nl}}
\newcommand{\Pj}{\mathsf P}
\newcommand{\Qj}{\mathsf Q}
\newcommand{\bv}{\bm v}
\newcommand{\bu}{\bm u}
\newcommand{\bR}{\bm R}
\newcommand{\bp}{\bm p}
\newcommand{\bF}{\bm F}
\newcommand{\bk}{\bm k}

\title{\bfseries Mechanical phase sensitivity and weak Kerr-response corrections across the local–nonlocal crossover in thermal Rydberg–EIT media}
\author{
Lintian Luo$^{1}$, Weixuan Gu$^{1}$, and Yan Li$^{1,2,*}$\\[0.45em]
\small $^{1}$School of Physics, East China Normal University, Shanghai 200241, China\\
\small $^{2}$Chongqing Key Laboratory of Precision Optics, Chongqing Institute of East China Normal University, Chongqing 401120, China\\
\small $^{*}$Corresponding author: \texttt{yli@phy.ecnu.edu.cn}
}
\date{}

\begin{document}
\maketitle

\begin{abstract}
Does the mechanical sensitivity of microscopic interaction phases imply a comparable sensitivity of the macroscopic optical response in thermal Rydberg electromagnetically induced transparency (EIT) media? To address this question, we derive coupled pair kinetic equations for a four-level double-EIT gas and construct a phase-corrected ballistic model with a matched thermal closure. A fractional change below $10^{-3}$ in the closest approach of two atoms can change their accumulated interaction phase by several radians, yet the total Kerr response is only weakly affected. At fixed density, the nonlocal-to-local Kerr magnitude ratio decreases by nearly five orders of magnitude from 1 mK to 400 K, with the nonlocal response peaking near 1 K. Thermal occupation of Doppler-selected resonances and slow ground-state population redistribution drive this crossover. The increasing relative phase correction to the nonlocal response is offset by the decreasing nonlocal contribution to the total response. In the baseline scan, the estimated changes in the total Kerr coefficient due to all retained dynamical corrections and the interaction-phase correction alone remain below $0.33\%$ and $0.11\%$, respectively. The leading force-free transport correction is linear in temperature at low temperatures, while the local and adiabatic nonlocal responses scale as $T^{-1/2}$ and $T^{-1}$ at high temperatures for integrable kernels with nonzero leading integrals. The separation between microscopic phase sensitivity and macroscopic optical robustness provides a physical basis for using Doppler-averaged adiabatic susceptibilities to describe the total Kerr response in the regime studied.
\end{abstract}

\noindent\textbf{Keywords:} Rydberg atoms; electromagnetically induced transparency; Kerr nonlinearity; thermal motion; pair correlations; nonlocal optical response.

\medskip
\noindent\textbf{PACS numbers:} 32.80.Ee, 42.50.Gy, 42.65.An, 42.65.Hw

\medskip
\section{Introduction}
\label{sec:intro}
Electromagnetically induced transparency (EIT) controls optical absorption and dispersion through atomic coherence \cite{Fleischhauer2005,Boyd2008}. In Rydberg media \cite{Gallagher1994,Adams2020}, strong interactions between highly excited atoms enable optical nonlinearities at low incident intensities \cite{Saffman2010,Peyronel2012,Sinclair2019,Qin2026}. Rydberg blockade, established in both ensembles and individual atom pairs \cite{Lukin2001,Tong2004,Singer2004,Urban2009}, mediates photon--photon interactions under EIT \cite{Gorshkov2011,Pritchard2010,Firstenberg2013} and enables single-photon switching \cite{Baur2014,Tiarks2014,Gorniaczyk2014}. Such interactions give rise to a spatially nonlocal optical response in addition to the single-atom susceptibility. The inverted-$Y$ double-EIT scheme, in which two probe polarizations share the intermediate and Rydberg levels, supports four self- and cross-Kerr coefficients derived previously for a cold gas \cite{Mu2021}.

The inverted-$Y$ configuration has a noninteracting EIT precedent \cite{Joshi2003} and is related to nonlinear magneto-optics \cite{Budker2002}. Pair correlations play a central role in interacting coherent population trapping and EIT \cite{Schempp2010,Sevincli2011J,Ates2011}, including nonlocal, dispersive and higher-order Kerr responses \cite{Sevincli2011PRL,Stanojevic2013,Bai2016}. Applications include structured-light propagation \cite{Bai2019}, polarization-qubit switching \cite{Ou2024}, and biphoton generation \cite{Zhao2024}. A recent reduced density-matrix expansion treats polarization rotation in a Raman-dressed cold Rydberg medium \cite{LuoPRA2026}. Here the focus is on the kinetic nonlinear response of the undressed system.

At finite temperature, Doppler shifts select different velocity classes, while relative motion makes the interaction experienced by each pair time dependent. Thermal EIT theory accounts for velocity-dependent internal dynamics and collisional line shapes \cite{Firstenberg2008,Finkelstein2023}; residual Doppler broadening in ladder EIT has been studied theoretically and experimentally \cite{Gea1995,Mohapatra2007,Schlossberger2026}. For thermal Rydberg atoms, a nonlocal optical theory incorporates the moving-atom interaction with an adiabatic treatment of its variation during correlation buildup \cite{Zhang2016}. Velocity-selective interaction-enhanced excitation and nonlinear spectroscopy provide further evidence of the importance of thermal dynamics \cite{Kara2018,Bhowmick2016}. Time-dependent studies of cold Rydberg EIT reveal a finite, interaction-dependent response time \cite{Zhang2018,Guo2020}. Even in a stationary driven gas, the pair coherence thus depends on its convective history.

Mechanical forces add another effect. Internal--motional coupling in Rydberg systems \cite{Pritchard2011,Li2013,Nill2025}, mechanical evolution under Rydberg forces \cite{Amthor2007,Amthor2007b}, repulsion-driven expansion \cite{Teixeira2015}, and collision-dominated optical regimes \cite{Bai2020} motivate a treatment beyond prescribed relative motion. Because the interaction projects onto the doubly excited state, different coherences experience different mechanical transport. Furthermore, weak mechanical deflection need not imply a small change in the accumulated interaction phase because of the steep distance dependence of the Rydberg interaction. A central question is therefore whether microscopic mechanical phase sensitivity necessarily translates into a comparable sensitivity of the macroscopic optical nonlinearity.

To address this question, we consider a uniform, continuously driven double-EIT gas with independently specified density and temperature. Starting from the reduced density-matrix hierarchy, we derive coupled pair kinetic equations that distinguish force-free and half-force transport of the relevant coherences. We then construct a phase-corrected ballistic theory to retain the force-induced change in the accumulated interaction phase and examine how this change enters the third-order optical response.

We find that strong microscopic phase sensitivity can coexist with macroscopic optical robustness. The relative interaction-phase correction to the nonlocal Kerr coefficient generally increases with temperature, whereas the nonlocal contribution to the total response decreases. We trace these opposing trends to the local--nonlocal crossover driven by Doppler-selected resonances and slow ground-state population redistribution. By deriving limiting temperature scalings and examining the effects of relaxation, control intensity and detuning, we further identify the conditions governing the relative nonlinearities and the importance of dynamical pair corrections. This separation of microscopic and macroscopic sensitivity provides a basis for determining which motional effects need to be retained in the optical modeling of thermal Rydberg--EIT experiments.

\section{Physical model and kinetic equations}
\label{sec:micro}
\subsection{Atomic configuration and rotating frame}
\begin{figure}[!t]
\centering
\includegraphics[width=.94\textwidth]{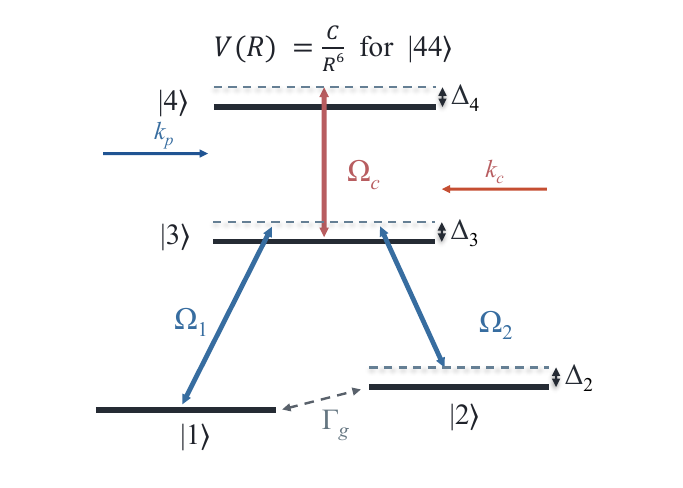}
\caption{Schematic inverted-$Y$ four-level configuration and counterpropagating probe and control fields. $\Gamma_g$ denotes symmetric incoherent ground-state exchange; only the pair state $|44\rangle$ experiences the repulsive van der Waals potential.}
\label{fig:levels}
\end{figure}

Consider identical $^{85}$Rb atoms with two lower Zeeman levels $|1\rangle$ and $|2\rangle$, an intermediate level $|3\rangle$, and a Rydberg level $|4\rangle$. We use the inverted-$Y$ scheme of Ref.~\cite{Mu2021}: the lower levels belong to $5S_{1/2},F=3,m_F=\pm1$, the intermediate state to $5P_{3/2},F=4,m_F=0$, and the upper state to $68S_{1/2}$. Two circularly polarized components of a probe field propagate along $+z$ and couple $j\leftrightarrow3$ ($j=1,2$); the control field propagates along $-z$ and couples $3\leftrightarrow4$ (Fig.~\ref{fig:levels}). We take the interaction to be diagonal in the doubly excited state, with repulsive angular-frequency potential $V(R)=-C_6/R^6=C/R^6$, $C>0$. The interaction energy is $\hbar V$. Long-range Rydberg interactions of this form are discussed in Ref.~\cite{Singer2005}. Atomic data and computational resources relevant to the chosen level configuration include Refs.~\cite{Sibalic2017,Steck85,Safronova2004}.
Let $E_{\alpha\beta}=|\alpha\rangle\langle\beta|$ and $N_4=E_{44}$. Define the half Rabi frequencies $\Omega_j=\wp_j\mathcal E_j/\hbar$ and $\Omega_c=\wp_c\mathcal E_c/\hbar$, with $\wp_j,\wp_c$ the polarization-projected transition dipoles and $\mathcal E_j,\mathcal E_c$ the positive-frequency field envelopes. The laboratory-frame Hamiltonian is
\begin{align}
 H_{\rm lab}={}&\sum_s\left[\frac{\bp_s^2}{2m}+\sum_\alpha E_\alpha^{\rm bare} E_{\alpha\alpha}^s-\bm d_s\cdot\bm E(\bm r_s,t)\right]\notag\\
 &+\hbar\sum_{a<b}V(R_{ab})N_4^aN_4^b ,\label{eq:lab}
\end{align}
where $E_\alpha^{\rm bare}$ are bare atomic energies (including the ground-state splitting), $\bm d_s$ is the dipole operator, and $\bm E$ is the real optical field. The probe components share a carrier; the control counterpropagates. Transforming with the carrier phases and applying the rotating-wave approximation (optical frequencies large compared with detunings, coupling and relaxation rates) gives the internal Hamiltonian in angular-frequency units,
\begin{align}
 h_s={}&-\sum_{\alpha=1}^{4}\Delta_{s\alpha} E_{\alpha\alpha}^{s}
 -\left(\sum_{j=1}^2\Omega_j E_{3j}^{s}+\Omega_c E_{43}^{s}+\mathrm{H.c.}\right),\label{eq:h}\end{align}
where $s$ labels an atom. With $k_p,k_c>0$ the magnitudes of the two wave vectors, we use
\begin{align}
\Delta_{s1}&=0, & \Delta_{s2}&=\Delta_2,\notag\\
\Delta_{s3}&=\Delta_3-k_p v_{sz}, &
\Delta_{s4}&=\Delta_4-(k_p-k_c)v_{sz}.\label{eq:doppler}
\end{align}
Here $\Delta_2=(E_1^{\rm bare}-E_2^{\rm bare})/\hbar$, $\Delta_3=\omega_p-(E_3^{\rm bare}-E_1^{\rm bare})/\hbar$, and $\Delta_4=\omega_p+\omega_c-(E_4^{\rm bare}-E_1^{\rm bare})/\hbar$, where $\omega_p$ and $\omega_c$ are the probe and control carrier frequencies. In particular $k_p-k_c<0$ for the 780-nm probe and 480-nm control. A positive longitudinal velocity shifts the one-photon and two-photon detunings in opposite directions. We retain the Doppler shifts but neglect the quadratic recoil shifts and the recoil velocities in the transport operators. This approximation requires recoil frequency shifts to be small on the relevant internal spectral scales and recoil-induced displacement to be small on the relevant spatial scales during the internal response. Appendix~\ref{app:rot} gives the transformation. We take a spatially uniform continuous-wave field and homogeneous gas: center-of-mass streaming of the optical envelopes and single-atom internal state then vanishes.

The joint Hamiltonian for a set of atoms $\mathcal A$, to this order in the recoil approximation, reads
\begin{equation}
 H_{\mathcal A}=\sum_{s\in\mathcal A}\left[\frac{\bp_s^2}{2m}+\hbar h_s\right]
 +\hbar\sum_{a<b\in\mathcal A} V(R_{ab}) N_4^a N_4^b .\label{eq:H}
\end{equation}
 The local dissipator is of Lindblad form \cite{Lindblad1976},
\begin{equation}
 \mathcal L_{\rm diss}\rho=\sum_\nu\left(J_\nu\rho J_\nu^\dagger-\tfrac12\{J_\nu^\dagger J_\nu,\rho\}\right),
\end{equation}
with $J_{j3}=\sqrt{\Gamma_3/2}E_{j3}$, $J_{34}=\sqrt{\Gamma_4}E_{34}$, $J_{12}=\sqrt{\Gamma_g}E_{12}$ and $J_{21}=\sqrt{\Gamma_g}E_{21}$. The ground-state exchange rate is defined per direction. We introduce
\begin{equation}
\begin{gathered}
 d_{s,\alpha\beta}=\Delta_{s\alpha}-\Delta_{s\beta}+\ii(g_\alpha+g_\beta)/2,\\
 (g_1,g_2,g_3,g_4)=(\Gamma_g,\Gamma_g,\Gamma_3,\Gamma_4).
\end{gathered}
 \label{eq:dab}
\end{equation}
Thus $d_{s,\beta\alpha}=-d_{s,\alpha\beta}^{*}$. The zero-probe ground state is the equal incoherent mixture when $\Gamma_g>0$. Pure dephasing, collisions, and externally prepared Rydberg populations are not included in the numerical model.

\subsection{Partial Wigner transformation and mechanical force}
For an ordered atom pair $(a,b)$, introduce the center-of-mass position $\bm R_c=(\bm r_a+\bm r_b)/2$ and momentum $\bm p_c=\bp_a+\bp_b$, and the canonical relative variables $\bR=\bm r_a-\bm r_b$ and $\bp=(\bp_a-\bp_b)/2$. The relative velocity is $\bu=\bp/\mu$ with $\mu=m/2$. The double-Rydberg projector is $\Pi=N_4^aN_4^b$. The Wigner transformation \cite{Wigner1932,Kapral1999,Boucher1988,Kapral2015} of the relative motional variables gives a matrix $W(\bR,\bp)$ in the internal Hilbert space. At leading order in motional gradients, the potential generates both a commutator and an anticommutator of the projector with the momentum derivative (Appendix~\ref{app:rot}).

The physical force on the relative momentum is
\begin{equation}
 \bF=-\hbar\nabla_{\bR}V=6\hbar C\frac{\bR}{R^8}.
\end{equation}
For a homogeneous pair with no higher-body source, the leading-gradient equation in these variables is
\begin{align}
 & (\partial_t+\bu\cdot\nabla_{\bR})W+\frac{\bF}{2}\cdot\{\Pi,\nabla_{\bp}W\}\notag\\
 &\qquad=-\ii[h_a+h_b+V\Pi,W]+\mathcal L_{\rm diss}W .\label{eq:wigner}
\end{align}
The center-of-mass velocity $\bm p_c/(2m)$ is retained in the individual Doppler labels. The Wigner truncation neglects higher motional gradients and the derivatives of the Doppler Hamiltonian associated with recoil velocities. The gradient expansion requires phase-space densities varying slowly on quantum motional scales and loses uniform validity at short separations.

For internal basis states $|m\rangle$ and $|n\rangle$, let $\pi_m,\pi_n\in\{0,1\}$ be their eigenvalues of $\Pi$. The diagonal potential acts on $W_{mn}$ as a phase frequency $V(\pi_m-\pi_n)$ and a mechanical force $(\pi_m+\pi_n)\bF/2$. An off-diagonal matrix element connecting $|44\rangle$ to an unshifted state therefore has half the relative force, while $W_{44,44}$ has the full force but no interaction commutator. The other coherences and populations are force free at this gradient order. In the pair coherence sector relevant to the third-order root optical response, the full-force population first occurs at fourth order and does not enter the retained pair block.

\subsection{Phase-space weights and weak-probe hierarchy}
The mechanical background is an independently prepared Maxwell gas of number density $N_a$, with $\sigma_T^2=k_BT/m$ and normalized velocity density
\begin{equation}
 F_T^{(3)}(\bv)=(2\pi\sigma_T^2)^{-3/2}\exp[-v^2/(2\sigma_T^2)].\label{eq:Maxwell}
\end{equation}
We use ordered root--partner densities; the one-atom phase-space density is normalized per $N_a$ and the pair density per $N_a^2$. For vanishing force the conditional internal matrix may be multiplied by the product of Maxwell densities. In the force-dependent equation the Maxwell product specifies the incoming weight, and the mechanical derivative acts on the weighted pair density.

The single-atom optical Bloch equations are the internal matrix equations at fixed Doppler label, whereas Eq.~\eqref{eq:wigner} evolves the pair matrix in relative phase space. To connect them, expand the reduced density-matrix hierarchy in powers of the probe amplitudes. In the zero-probe state only the two ground levels are occupied. The excitation degree at probe order $n$ is at most $n$ (the degree counts excited indices on both sides of an operator). Each partner Rydberg projector raises the minimum degree by two. Consequently the third-order root optical coherence couples to a pair sector of degree three, but not to a third atom, which would require degree five. The mechanical anticommutator obeys the same counting. The probe expansion thus closes the pair hierarchy at this order. A related fixed-geometry selection rule is given in Ref.~\cite{Luo2026}; the hierarchy and the explicit blocks are detailed in Appendix~\ref{app:matrix}. The root--partner contribution is ordered and carries $N_a^2$.

\section{Pair correlations and third-order susceptibilities}
\label{sec:response}
\subsection{Single-atom coefficients}
In the uniform continuous-wave limit the one-atom density matrix can be expanded in the probe amplitudes with steady incoming ground populations $1/2$. The first-order coherences are $\rho_{3j}^{[1]}=\Omega_j c_{3j}$ and $\rho_{4j}^{[1]}=\Omega_j c_{4j}$. At each longitudinal velocity $v$ they satisfy
\begin{equation}
 A_j\begin{pmatrix}c_{3j}\\c_{4j}\end{pmatrix}=-\frac12\begin{pmatrix}1\\0\end{pmatrix},\quad
 A_j=\begin{pmatrix}d_{3j}&\Omega_c^*\\\Omega_c&d_{4j}\end{pmatrix}.
\end{equation}
Suppressing the atom index when unambiguous, define
\begin{equation}
 D_j=|\Omega_c|^2-d_{3j}d_{4j},\qquad
 c_{3j}=\frac{d_{4j}}{2D_j},\quad c_{4j}=-\frac{\Omega_c}{2D_j}.\label{eq:c}
\end{equation}
The coefficients of $|\Omega_l|^2$ in the second-order excited-state elements $\rho_{\alpha\beta}^{[2]}$ are denoted $P_{\alpha\beta;l}$ ($\alpha,\beta=3,4$). They are independent of interactions at this order. Explicitly,
\begin{align}
 P_{33;l}&=\frac{2\operatorname{Im}c_{3l}}{\Gamma_3},\label{eq:pop}\\
 P_{44;l}&=\frac{2\operatorname{Im}[\Omega_c^*(c_{4l}-\Omega_cP_{33;l})/d_{43}]}{\Gamma_4-2|\Omega_c|^2\operatorname{Im}(1/d_{43})},\\
 P_{43;l}&=\frac{c_{4l}-\Omega_cP_{33;l}+\Omega_cP_{44;l}}{d_{43}}.
\end{align}
The coefficients $G_{j;l}$ of $|\Omega_l|^2$ in $\rho_{jj}^{[2]}$ satisfy trace conservation and a difference equation,
\begin{align}
 G_{1;l}+G_{2;l}&=-P_{33;l}-P_{44;l},\\
 G_{1;l}-G_{2;l}&=(\delta_{l2}-\delta_{l1})\frac{\operatorname{Im}c_{3l}}{\Gamma_g}.\label{eq:Gdiff}
\end{align}
For the Raman coherence write $\rho_{21}^{[2]}=\Omega_1\Omega_2^* C_{21}$, where
\begin{equation}
 C_{21}=\frac{c_{32}^*-c_{31}}{d_{21}},\qquad C_{12}=C_{21}^*.
\end{equation}

\subsection{The twelve-component kinetic equation}
For a fixed channel $jl$ and an ordered pair $(a,b)$, define $Y^{\alpha\beta}$ as the coefficient of $\Omega_j\Omega_l$ in the pair matrix element $\langle \alpha\beta|W|jl\rangle$ and $X^{\alpha,\beta\gamma}$ as the coefficient of $\Omega_j|\Omega_l|^2$ in $\langle\alpha\beta|W|j\gamma\rangle$ ($\alpha,\beta,\gamma\in\{3,4\}$). The $Y$ block drives the $X$ block. The required four second-order and eight third-order components are collected as

\begin{equation}
 Z=(Y^{44},Y^{43},Y^{34},Y^{33},X^{3,33},X^{3,43},X^{3,44},X^{3,34},X^{4,33},X^{4,43},X^{4,44},X^{4,34})^{\mathsf T}.\label{eq:order}
\end{equation}

The bra-side state is doubly Rydberg excited in components 1, 10, and 11. Introduce the projectors
\begin{equation}
 \Pj=\operatorname{diag}(1,0,0,0,0,0,0,0,0,1,1,0),\quad \Qj=I-\Pj .\label{eq:P}
\end{equation}
At order two, $Y$ is driven by first-order single-atom coherences. At order three, $X$ is driven by $Y$ and products of lower-order single-atom coefficients. Projecting the pair kinetic equation onto this closed sector gives
\begin{equation}
 {[\ii D_0+\ii\lambda\Pj D_F+M_0-V\Pj]Z_\lambda=S},\label{eq:C}
\end{equation}
where
\begin{equation}
 D_0=\bu\cdot\nabla_{\bR},\qquad D_F=\tfrac12\bF\cdot\nabla_{\bp},\qquad S=B f_0 .
\end{equation}
Here $B$ is the twelve-component source assembled from lower-order one-atom coefficients. In the momentum measure $f_0=F_p(\bp_a)F_p(\bp_b)$ with $F_p(\bp)=m^{-3}F_T^{(3)}(\bp/m)$. The matrix $M_0$ depends on the current longitudinal Doppler labels but not on $R$ (Appendix~\ref{app:matrix}). At large incoming separation, $Z_\lambda\to f_0 z_\infty$, with $M_0 z_\infty=B$, $Y^{\alpha\beta}/f_0\to c_{\alpha j}^{a}c_{\beta l}^{b}$ and $X^{\alpha,\beta\gamma}/f_0\to c_{\alpha j}^{a}P_{\beta\gamma;l}^{b}$.

The parameter $\lambda$ scales the force terms. We refer to $\lambda=1$ in Eq.~\eqref{eq:C} as model C, and to $\lambda=0$ as model B (force-free ballistic dynamics). Dropping $D_0$ as well yields model A, the instantaneous adiabatic response $Z_A=f_0 z_A$ with $z_A=(M_0-V\Pj)^{-1}B$. In model C, the three half-force and nine zero-force components couple at common phase-space points.

\subsection{Local and nonlocal susceptibilities}
The single-atom reduced dynamics follows by tracing the many-atom equation over the other atoms. With $\mathcal L_a$ the one-atom generator and $\mathcal L_{ab}$ the pair interaction generator, this has the structure
\begin{equation}
 \partial_t\rho_a=\mathcal L_a\rho_a+\sum_{b\ne a}\tr_b(\mathcal L_{ab}\rho_{ab}).\label{eq:reduced}
\end{equation}
The trace includes the partner motional variables. In the uniform gas the ordered partner sum becomes a density-weighted pair integral. The local third-order coherence is driven by the second-order single-atom populations and Raman coherence; the interaction contribution enters the $4j$ equation through $X^{4,44}=Z_{11}$. Both contributions are propagated by the same two-level coherence matrix $A_j$ of the $3j$ and $4j$ equations. This yields an additive decomposition of the root coherence at third order (Appendix~\ref{app:susceptibility}).

We use $P_j^{(+)}=\epsilon_0[\chi_j^{(1)}+\sum_l\chi_{jl}^{(3)}|\mathcal E_l|^2]\mathcal E_j+O(\mathcal E^5)$ in the uniform-field limit. Define $b_{jl}=|\wp_j|^2|\wp_l|^2/(\epsilon_0\hbar^3)$ and the normalized longitudinal Maxwell density $F_T(v)=\exp[-v^2/(2\sigma_T^2)]/(\sqrt{2\pi}\sigma_T)$. The linear susceptibility is
\begin{equation}
 \chi_j^{(1)}=\frac{N_a|\wp_j|^2}{\epsilon_0\hbar}\int\dd v\,F_T(v)c_{3j}(v).
\end{equation}
Solving the third-order one-atom equations gives
\begin{align}
 L_{jl}(v)={}&\frac{1}{D_j}\big[d_{4j}(G_{j;l}-P_{33;l})\notag\\
 &+\Omega_c^*P_{43;l}+d_{4j}\delta_{l,3-j}C_{3-j,j}\big],\label{eq:L}\\
 \chi_{jl,\loc}^{(3)}={}&N_a b_{jl}\int\dd v\,F_T(v)L_{jl}(v).\label{eq:local}
\end{align}
Here $j$ labels the probed coherence and $l$ the probe intensity. The Kronecker delta selects the Raman term for cross-Kerr channels.

For the interaction contribution, integration by parts first in the partner momentum and then in the root momentum gives
\begin{align}
 \chi_{jl,\nl}^{(3)}[Z]={}&N_a^2 b_{jl}\int\dd^3R\dd^3p_a\dd^3p_b\notag\\
 &\times\left[K_j V+\frac{\ii\lambda}{2}\nabla_{\bp_a}K_j\cdot\bF\right]Z_{11},\label{eq:susceptibility}
\end{align}
where $K_j(v)=\Omega_c^*/D_j(v)$ and $v=p_{az}/m$ in the momentum derivative. The two terms arise from the interaction commutator and the mechanical anticommutator, respectively. The integration assumes vanishing momentum boundary terms on the full domain. In particular,
\begin{equation}
 K_j'(v)=-\frac{\Omega_c^*}{D_j(v)^2}\big[k_p d_{4j}+(k_p-k_c)d_{3j}\big].
\end{equation}
The total coefficient is
\begin{equation}
 \chi_{jl}^{(3)}=\chi_{jl,\loc}^{(3)}+\chi_{jl,\nl}^{(3)}.\label{eq:total}
\end{equation}
The local and nonlocal terms add as complex amplitudes; their real and imaginary parts describe dispersion and absorption, respectively. Here nonlocal denotes the interaction-induced contribution in the uniform-field limit. Equation~\eqref{eq:susceptibility} applies to all models: $\lambda=0$ for A and B, and $\lambda=1$ for C and D.

\section{Force-induced changes in the interaction phase}
\label{sec:mech}
\subsection{Half-force characteristics}
The three interaction-sensitive components of Eq.~\eqref{eq:C} have characteristics generated by $D_0+\lambda D_F$. Along these curves $\dot{\bR}=\bu$ and $\mu\dot{\bu}=\lambda\bF/2$. We call these curves half-force characteristics. Write $U=|\bu|$, $w=\bu\cdot\widehat{\bR}$, $\ell=|\bR\times\bu|$ and $a_m=\hbar C/\mu$. The force is central, so $\ell$ is conserved and the effective mechanical energy is $\mu U^2/2+\lambda\hbar V/2$. In the collision plane the equations are
\begin{align}
 \dot R=w,\quad \dot w=\frac{\ell^2}{R^3}+\frac{3\lambda a_m}{R^7},\quad \dot\varphi=\frac{\ell}{R^2},\\
 U^2=w^2+\ell^2/R^2,\qquad U^2+\lambda a_m/R^6=U_\infty^2 .\label{eq:energy}
\end{align}
The force-free impact parameter for an incident speed $U_\infty$ is $b_\infty=\ell/U_\infty$. The closest approach satisfies
\begin{equation}
 1=(b_\infty/R_{\min})^2+\frac{\lambda a_m}{b_\infty^6 U_\infty^2}(b_\infty/R_{\min})^6 .
\end{equation}
The incident mechanical parameter $\varepsilon_\infty=3a_m/(b_\infty^6 U_\infty^2)$ is three times the ratio of the half-force potential energy at $b_\infty$ to the incident relative kinetic energy. Expanding the turning-point equation gives
\begin{equation}
 \frac{R_{\min}-b_\infty}{b_\infty}=\frac{\lambda\varepsilon_\infty}{6}+O(\varepsilon_\infty^2).\label{eq:turning}
\end{equation}
 The dimensionless phase of a force-free trajectory is
\begin{equation}
 \Phi_0=\int_{-\infty}^{\infty}\frac{C\,\dd t}{(b_\infty^2+U_\infty^2t^2)^3}=\frac{3\pi C}{8b_\infty^5 U_\infty} .\label{eq:Phi0}
\end{equation}
We compare the phase on a half-force characteristic with this ballistic phase at the same incoming energy and angular momentum.

\subsection{Force-induced correction to the interaction phase}
At a current phase-space point with $\ell>0$, define $\theta=\arctan(Rw/\ell)$, so that $R=\ell/(U\cos\theta)$ and $w=U\sin\theta$. On a half-force characteristic, $\theta$ advances from $-\pi/2$ on the incoming branch to $\pi/2$ on the outgoing branch. For the orientation-independent scalar phase, the streaming operators at fixed $\ell$ reduce to
\begin{align}
 D_0&=g_0\partial_\theta, & g_0&=\ell/R^2,\notag\\
 D_F&=a_U\partial_U+g_F\partial_\theta, & a_U&=3a_m\sin\theta/R^7,\notag\\
 &&g_F&=3a_m\cos^2\theta/(\ell R^6).\label{eq:DF}
\end{align}
The full angular derivative and chain rule are given in Appendix~\ref{app:phase}. Isolating the potential part of the homogeneous equation on the interaction-sensitive components gives $\ii(D_0+\lambda D_F)Z_h-VZ_h=0$. Its scalar phase factor is $\exp(-\ii\psi_\lambda)$.

The accumulated interaction phase $\psi_\lambda$ satisfies
\begin{equation}
 (D_0+\lambda D_F)\psi_\lambda=V,\qquad \psi_\lambda|_{\rm in}=0.\label{eq:psi}
\end{equation}
At fixed current $(U,\theta,\ell)$, the speed squared $q(\vartheta)$ on the backward half-force characteristic is the positive solution of
\begin{align}
 q+\frac{\lambda a_m}{\ell^6}q^3\cos^6\vartheta
 =U^2+\frac{\lambda a_m}{\ell^6}U^6\cos^6\theta .\label{eq:q}
\end{align}
Integration along the characteristic gives
\begin{equation}
 \psi_\lambda=\frac{C}{\ell^5}\int_{-\pi/2}^{\theta}\frac{q(\vartheta)^2\cos^4\vartheta}{1+3\lambda a_m q(\vartheta)^2\cos^6\vartheta/\ell^6}\dd\vartheta .\label{eq:exactpsi}
\end{equation}

For the reference ballistic ray through the current point, define $b=\ell/U$ and $t=(b/U)\tan\theta$, together with
\begin{align}
 \kappa&=C/(b^5U),&\varepsilon&=3a_m/(b^6U^2),\notag\\
 h(\theta)&=\int_{-\pi/2}^\theta\cos^4\vartheta\dd\vartheta,&
 I_{10}(\theta)&=\int_{-\pi/2}^\theta\cos^{10}\vartheta\dd\vartheta .
\end{align}
To expand the integral at fixed current $(U,\theta,\ell)$, first solve Eq.~\eqref{eq:q} perturbatively:
\begin{align}
 q(\vartheta)=U^2+\frac{\lambda a_m U^6}{\ell^6}
 (\cos^6\theta-\cos^6\vartheta)+O(\lambda^2).\label{eq:qexp}
\end{align}
Substitution into Eq.~\eqref{eq:exactpsi} and expansion of its integrand yields $\psi_\lambda=\psi_0+\lambda\psi_1+O(\lambda^2)$, with
\begin{align}
 \psi_0&=\kappa h,\notag\\
 \psi_1&=\frac{\varepsilon\kappa}{3}[2\cos^6\theta\,h-5I_{10}(\theta)].\label{eq:psi1}
\end{align}
For the complete encounter at fixed incoming labels, $I_{10}(\pi/2)=63\pi/256$ gives the first-order correction at $\lambda=1$:
\begin{equation}
 \delta\Phi^{(1)}=-\frac{315\pi\hbar C^2}{256\mu b_\infty^{11}U_\infty^3},\qquad
 \eta_\infty\equiv|\delta\Phi^{(1)}|=\frac{35}{32}\varepsilon_\infty\Phi_0.\label{eq:eta}
\end{equation}
In the outgoing limit $b=b_\infty$ and $U=U_\infty$. For a reference ballistic ray we use $\eta=315\pi\hbar C^2/(256\mu b^{11}U^3)$, the same complete-encounter phase scale evaluated at its labels. Equations~\eqref{eq:turning} and \eqref{eq:eta} imply $\eta_\infty\simeq(105/16)\Phi_0(R_{\min}-b_\infty)/b_\infty$ at $\lambda=1$. Thus a small fractional change in the distance can generate an appreciable absolute phase correction if $\Phi_0$ is large. For $\varepsilon\ll1$ and $\varepsilon\eta\ll1$, the first-order phase expansion can remain accurate even when $\eta=O(1)$ or larger; in this regime we retain the full exponential $\exp[-\ii(\psi_0+\psi_1)]$.
\begin{figure}[!t]
\centering
\includegraphics[width=.92\textwidth]{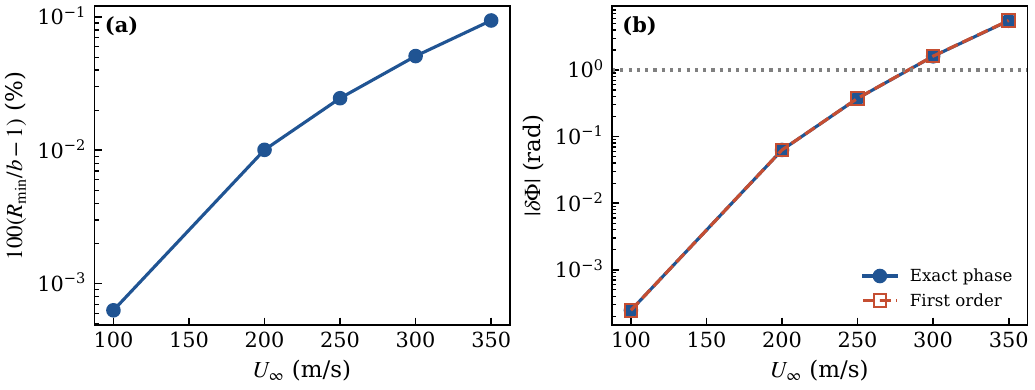}
\caption{Separation of mechanical and phase scales for a half-force characteristic at fixed $\ell=600\ \mu\mathrm{m}^2/\mu\mathrm{s}$. (a) Relative change in the closest distance; (b) accumulated-phase correction from the scalar characteristic and its first-order expansion. The reference impact parameter is $\ell/U_\infty$. Lines connect the five calculated characteristic points.}
\label{fig:phase}
\end{figure}

Figure~\ref{fig:phase} illustrates the scale separation at fixed $\ell=600\ \mu\mathrm{m}^2/\mu\mathrm{s}$. As $U_\infty$ increases from 100 to $350\ \mathrm{m/s}$, the reference impact parameter decreases from 6 to $1.714\ \mu$m. At the upper speed the closest distance changes by $0.0942\%$ (about $1.61$ nm), whereas the ballistic phase is $893.663$ rad and the exact force-induced interaction-phase correction is $-5.499$ rad. Its first-order estimate is $-5.546$ rad. At fixed $\ell$, $\varepsilon_\infty\propto U_\infty^4$, $\Phi_0\propto U_\infty^4$ and $\eta_\infty\propto U_\infty^8$. In the coupled equation the phase is evaluated at $U=|\bp|/\mu$, $\ell=|\bR\times\bp|/\mu$ and $\theta=\arctan[(\bR\cdot\bp)/|\bR\times\bp|]$.

\section{Phase-corrected ballistic theory}
\label{sec:D}
\subsection{Exact transformation and envelope approximation}
The three half-force components share the same interaction phase, which can be separated by the transformation
\begin{equation}
 E_\lambda=\exp(-\ii\Pj\psi_\lambda)=\Qj+\ee^{-\ii\psi_\lambda}\Pj,\qquad Z_\lambda=E_\lambda Y_\lambda.
\end{equation}
Using $DE_\lambda=-\ii\Pj E_\lambda D\psi_\lambda$ for any derivative $D$ and Eq.~\eqref{eq:psi}, Eq.~\eqref{eq:C} becomes
\begin{align}
 & [\ii D_0+\ii\lambda\Pj D_F+E_\lambda^{-1}M_0E_\lambda]Y_\lambda\notag\\
 &\qquad=E_\lambda^{-1}S .\label{eq:transformed}
\end{align}
At first order, $D_0\psi_0=V$ and $D_0\psi_1=-D_F\psi_0$. Replacing the exact phase by $\psi_0+\lambda\psi_1$ in the transformation introduces the additional term $\lambda^2(D_F\psi_1)\Pj Y_\lambda$ on the left. In block ordering $(\Qj,\Pj)$,
\begin{equation}
\begin{aligned} E_\lambda^{-1}M_0E_\lambda&=\begin{pmatrix}M_{qq}&\ee^{-\ii\psi_\lambda}M_{qh}\\\ee^{\ii\psi_\lambda}M_{hq}&M_{hh}\end{pmatrix},\\
 E_\lambda^{-1}S&=\binom{S_q}{\ee^{\ii\psi_\lambda}S_h}.\end{aligned}
\end{equation}
The off-diagonal blocks and source retain the phase history of the driven coherences.

Model D neglects the mechanical envelope derivative $\ii\lambda\Pj D_FY_\lambda$ and retains the leading force-induced correction to the interaction phase. With the exact phase, neglecting the envelope derivative alone gives the effective rate $D_0\psi_\lambda$. Using $\psi_0+\lambda\psi_1$ instead and transforming back gives
\begin{equation}
 {[\ii D_0+M_0-V_{D,\lambda}\Pj]Z_{D,\lambda}=S},\quad
 V_{D,\lambda}=V+\lambda D_0\psi_1 .\label{eq:D}
\end{equation}
At a fixed ballistic label $b,U$, use Eq.~\eqref{eq:psi1} to obtain
\begin{equation}
 V_{D,\lambda}=V\{1-\lambda\varepsilon[4\sin\theta\cos\theta\,h(\theta)+\cos^6\theta]\} .\label{eq:VD}
\end{equation}
The effective phase rate $V_{D,\lambda}$ is asymmetric between the incoming and outgoing branches. The physical potential and force in Eq.~\eqref{eq:susceptibility} remain unchanged.

The omitted terms are mechanical envelope transport (including Maxwell and Doppler feedback) and higher-order phase terms; their residual is given in Appendix~\ref{app:phase}. The envelope derivative can remain significant near sharp resonances.

Since $D_0 f_0=0$, model D permits the normalization $z_D=Z_D/f_0$ along each independent ray. With the ballistic time $t$ and incoming free product $z_\infty$, we have
\begin{align}
 \dot z_D&=\ii(M_0-V_{D,\lambda}\Pj)z_D-\ii B,\label{eq:odeD}\\
 z_D(t\to-\infty)&=z_\infty.\notag
\end{align}
The Doppler labels are constant on each reference ray. Equation~\eqref{eq:odeD} reduces to B at $\lambda=0$ and to the independent-atom product at $C=0$.

\subsection{Matched closure for the thermal average}
The thermal distribution samples arbitrarily small $b$ and $U$, so neither $\varepsilon\propto b^{-6}U^{-2}$ nor $\varepsilon\eta\propto b^{-17}U^{-5}$ is uniformly small. We use a phenomenological matched closure for the thermal average,
\begin{align}
 z_{D^*}&=(1-\mathcal W)z_A+\mathcal W z_D,\label{eq:stars}\\
 z_{B^*}&=(1-\mathcal W)z_A+\mathcal W z_B.\notag
\end{align}
Slow encounters can favor adiabatic following, and the algebraic response retains blockade, internal couplings and relaxation. Under strong blockade, the interaction-sensitive components decrease as $V^{-1}$ when the unshifted block is invertible [Eq.~\eqref{eq:Schur}]. We use A as a phenomenological continuation outside the phase-expansion regime, where full coupled phase-space transport would be needed to resolve the force dynamics.

We set the common weight by the two scalar-phase ordering conditions,
\begin{equation}
 \mathcal W=s(\varepsilon;0.02,0.05)s(\varepsilon\eta;0.1,0.3),\label{eq:switch}
\end{equation}
where the smooth decreasing switch is
\begin{equation}
 s(x;a,c)=\begin{cases}
 1,&x\le a,\\
 1-3y^2+2y^3,&a<x<c,\\
 0,&x\ge c,
 \end{cases}\quad y=\frac{x-a}{c-a}.
\end{equation}
The first pair corresponds to leading closest-approach changes of approximately $0.33$--$0.83\%$; the second restricts the scale of higher phase terms. Since $b$ and $U$ are constant on a free ray, so is $\mathcal W$. The common weight gives $z_{D^*}-z_{B^*}=\mathcal W(z_D-z_B)$, isolating the interaction-phase contribution at fixed matching prescription.

\subsection{Reduction of the thermal integral}
For A, B and D we write $Z=f_0z$ and use the velocity measure. Hereafter $v_a$ and $v_b$ without boldface denote longitudinal velocities, $r=|\bu_\perp|$ is the transverse relative speed, and $U=[(v_a-v_b)^2+r^2]^{1/2}$. The transverse center-of-mass velocity affects neither the Doppler labels nor the relative dynamics and integrates out. Rotation about the optical axis removes the transverse-velocity azimuth, leaving the normalized distribution $f_\perp(r)=\mu r\exp[-\mu r^2/(2k_BT)]/(k_BT)$.

For fixed $\bu$, write $\bR=\bm b+\bu t$ with $\bm b\perp\bu$, $R=(b^2+U^2t^2)^{1/2}$. The volume element is $\dd^3R=Ub\,\dd b\,\dd t\,\dd\zeta$, where $\zeta$ is the azimuth of $\bm b$ about $\bu$. The ballistic state and its matching weight are independent of this azimuth. In the explicit force term of Eq.~\eqref{eq:susceptibility}, $R_z=b_z+(v_a-v_b)t$ and $\int_0^{2\pi}b_z\dd\zeta=0$. Thus the only surviving projection is $(v_a-v_b)t$. The Jacobians and Maxwell reduction are derived in Appendix~\ref{app:thermal}.

Define the five-dimensional integration measure over $v_a,v_b,t\in\mathbb R$ and $r,b>0$,
\begin{equation}
\begin{aligned}
 \dd\Gamma={}&2\pi F_T(v_a)F_T(v_b)f_\perp(r)\,Ub\\
 &\times\dd v_a\dd v_b\dd r\dd b\dd t.\label{eq:measure}
\end{aligned}
\end{equation}
The matched phase-corrected susceptibility ($\lambda=1$) is then
\begin{align}
 \chi_{jl,\nl,D^*}^{(3)}={}&N_a^2 b_{jl}\int\dd\Gamma\,(z_{D^*})_{11}\notag\\
 &\times\left[\frac{C K_j(v_a)}{R^6}
 +\frac{3\ii\hbar C K'_j(v_a)(v_a-v_b)t}{mR^8}\right].\label{eq:thermal}
\end{align}
The same reduction applies to B and $B^*$ with the explicit force term absent.

\subsection{Adiabatic baseline and physical corrections}
For model A, partition $M_0$ into $h=(1,10,11)$ and $q=(2,\ldots,9,12)$. Algebraic elimination of the $q$ components gives
\begin{align}
 M_e&=M_{hh}-M_{hq}M_{qq}^{-1}M_{qh},\\
 B_e&=B_h-M_{hq}M_{qq}^{-1}B_q,\\
 (z_A)_h&=(M_e-VI_3)^{-1}B_e .\label{eq:Schur}
\end{align}
For invertible blocks and the principal square root with the spectrum of $-M_e$ off the nonpositive real axis, the radial interaction integral is
\begin{equation}
 4\pi\int_0^\infty R^2\dd R\,V(z_A)_{11}
 =-\frac{2\pi^2\sqrt C}{3}\,e_X^{\mathsf T}(-M_e)^{-1/2}B_e,\label{eq:radial}
\end{equation}
where $e_X=(0,0,1)^{\mathsf T}$ selects the target in the $h$ block. The transformation $y=R^3$ and analytic continuation of a scalar resolvent integral give Eq.~\eqref{eq:radial}; see Appendix~\ref{app:radial}.

The full A baseline is consequently a two-dimensional longitudinal velocity integral,
\begin{align}
 \chi_{jl,\nl,A}^{(3)}={}&-\frac{2\pi^2N_a^2b_{jl}\sqrt C}{3}\int\dd v_a\dd v_b\,F_T(v_a)F_T(v_b)\notag\\
 &\times K_j(v_a)e_X^{\mathsf T}(-M_e)^{-1/2}B_e.\label{eq:Athermal}
\end{align}

The matched closure naturally separates three physical corrections to this baseline. The difference $z_{B^*}-z_A=\mathcal W(z_B-z_A)$ measures the change from instantaneous response to free transport at fixed closure. The difference $z_{D^*}-z_{B^*}=\mathcal W(z_D-z_B)$ isolates the interaction-phase contribution in the coupled pair dynamics. Finally, the explicit force term is present in $D^*$, but the A part is even in $t$ and its contribution vanishes against the odd factor $t/R^8$. With channel indices implicit, Eq.~\eqref{eq:thermal} therefore gives
\begin{align}
 \delta\chi_{\rm na}={}&N_a^2b_{jl}\int\dd\Gamma\,\frac{CK_j(v_a)}{R^6}
 \mathcal W(z_B-z_A)_{11},\label{eq:delta_na}\\
 \delta\chi_\phi={}&N_a^2b_{jl}\int\dd\Gamma\,\frac{CK_j(v_a)}{R^6}
 \mathcal W(z_D-z_B)_{11},\label{eq:delta_phi}\\
 \delta\chi_F={}&N_a^2b_{jl}\int\dd\Gamma\,\frac{3\ii\hbar C K'_j(v_a)}{mR^8}\notag\\
 &\times(v_a-v_b)t\,\mathcal W(z_D)_{11}.\label{eq:delta_F}
\end{align}
The nonadiabatic and interaction-phase contributions arise from changes in the pair coherence entering the interaction term; the force correction comes directly from the reduced one-atom equation, evaluated with the phase-corrected coherence. In consequence,
\begin{align}
 \chi_{\nl,B^*}^{(3)}&=\chi_{\nl,A}^{(3)}+\delta\chi_{\rm na},\notag\\
 \chi_{\nl,D^*}^{(3)}&=\chi_{\nl,A}^{(3)}+\delta\chi_{\rm na}+\delta\chi_\phi+\delta\chi_F.\label{eq:decompose}
\end{align}

\paragraph{Numerical evaluation.} The adiabatic radial integral is evaluated analytically over the full domain. For dynamical corrections we use $|v_a|,|v_b|\le8\sigma_T$, $|Ut/b|\le12$ for the deviation from the incoming product, and $b\in[b_{\min},\max(20\,\mu\mathrm m,4b_*,2b_{\min})]$, with $b_{\min}$ the lower edge of the support of $\mathcal W$ and $b_*=(C/\min_i|\lambda_i(M_e)|)^{1/6}$. Longitudinal importance-weight products below $10^{-15}$ are omitted; two independent samples estimate the spread of the dynamical corrections.

\section{Temperature dependence of optical nonlinearities}
\label{sec:thermal}
We consider the parameters in Table~\ref{tab:parameters}, with the atomic scheme and optical scales inherited from Ref.~\cite{Mu2021}. Unless explicitly varied, the density is fixed at $4\times10^{10}\ \mathrm{cm}^{-3}$ and the temperature is independently specified. All reported coefficients are weak-field Taylor coefficients in SI units $\mathrm{m}^2/\mathrm{V}^2$. A small $\Gamma_g$ requires correspondingly small probe intensities and a sufficiently long preparation time to realize the continuous-wave steady state.
\begin{table}[!ht]
\centering
\caption{Default atomic and optical parameters.}
\label{tab:parameters}

\begin{tabular}{ll}
\toprule
Quantity&Value\\
\midrule
$\Delta_{1,2,3,4}/(2\pi)$&$0,\ 0.5,\ 100,\ 2$ MHz\\
$\Omega_c/(2\pi)$&31 MHz\\
$\Gamma_3,\Gamma_4,\Gamma_g$ ($/2\pi$)&$6.06,\ 0.02,\ 0.0016$ MHz\\
$C/(2\pi)$&$625600\ \mathrm{MHz}\,\mu\mathrm{m}^6$\\
$\lambda_p,\lambda_c$&780, 480 nm\\
$N_a$&$4\times10^{10}\ \mathrm{cm}^{-3}$\\
$|\wp_1|=|\wp_2|$&$3.584\times10^{-29}$ C m\\
$m$&$1.41\times10^{-25}$ kg\\
\bottomrule
\end{tabular}
\end{table}
\subsection{Local and nonlocal magnitudes}
\begin{figure}[!t]
\centering
\includegraphics[width=.92\textwidth]{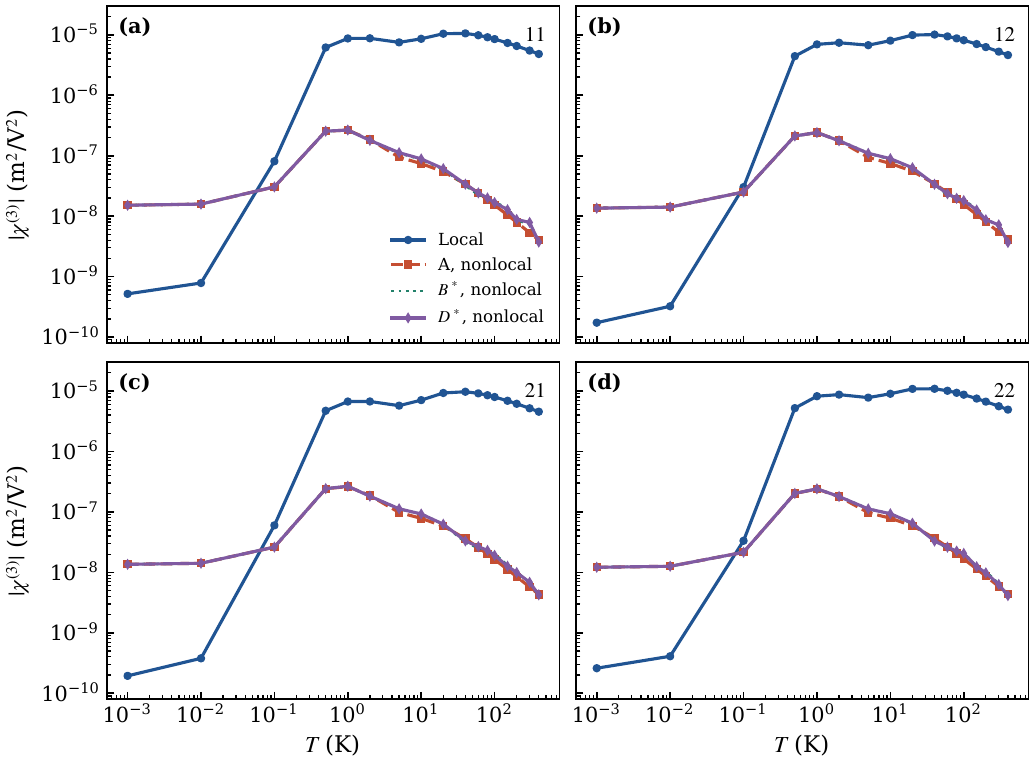}
\caption{Local and nonlocal Kerr magnitudes for the four probe channels at the 17 calculated temperatures. Panels (a)--(d) show $11$, $12$, $21$ and $22$, respectively. The three nonlocal models are A (adiabatic), $B^*$ (matched ballistic), and $D^*$ (matched phase-corrected ballistic, including the explicit force contribution). Lines guide the eye. The local response is identical for all three models.}
\label{fig:thermal}
\end{figure}
Figure~\ref{fig:thermal} presents the local and nonlocal contributions over $T=0.001$--400 K. The nonlocal part is large relative to the local part in the millikelvin region. On heating toward $0.1$--1 K, the local magnitude increases steeply by several orders of magnitude. The nonlocal term is also enhanced in this interval, but less rapidly. At higher temperature the response is predominantly local. There is a broad high-temperature decrease, with a structure on the scale of tens of kelvin in the local response. The complex coefficients are given in Appendix~\ref{app:complex}.

\begin{figure}[!t]
\centering
\includegraphics[width=.92\textwidth]{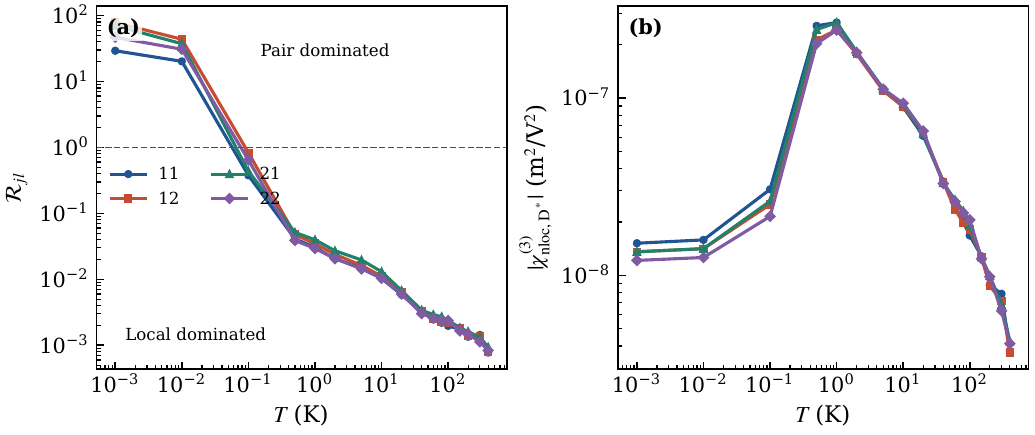}
\caption{(a) Temperature-controlled crossover, measured by the nonlocal-to-local magnitude ratio $\mathcal R_{jl}$ in the matched $D^*$ estimate. Dashed line: equality of magnitudes. (b) Absolute nonlocal magnitudes, showing a finite-temperature maximum for each channel. Data are from the same 17 temperatures as Fig.~\ref{fig:thermal}.}
\label{fig:crossover}
\end{figure}

We quantify the relative magnitude by
\begin{equation}
 \mathcal R_{jl}(T)=\frac{|\chi_{jl,\nl,D^*}^{(3)}|}{|\chi_{jl,\loc}^{(3)}|} .\label{eq:Rratio}
\end{equation}
The condition $\mathcal R_{jl}=1$ defines a smooth crossover of the complex-response magnitudes. Figure~\ref{fig:crossover}(a) shows that all four channels pass from nonlocal dominance to local dominance. At 1 mK the ratios are $29.25$, $78.39$, $69.97$ and $46.76$ for channels $11$, $12$, $21$ and $22$, respectively; at 400 K they are all below $10^{-3}$. The ratios vary by 4.6--5.0 decades. Logarithmic interpolation between the sampled temperatures 0.01 and 0.1 K gives crossing temperatures of 56.9, 89.8, 65.1 and 77.0 mK for channels 11, 12, 21 and 22, respectively (approximately 57--90 mK).

The largest sampled nonlocal magnitudes occur at 1 K for all four channels, ranging from $2.411\times10^{-7}$ to $2.662\times10^{-7}\ \mathrm{m}^2/\mathrm{V}^2$ [Fig.~\ref{fig:crossover}(b)]. For example, the $11$ nonlocal magnitude increases from $1.52\times10^{-8}$ at 1 mK to $2.66\times10^{-7}\ \mathrm{m}^2/\mathrm{V}^2$ at the 1 K point, an enhancement of about 17.5. It decreases again at higher temperatures. The adiabatic baseline exhibits the same maximum near 1 K. The finite-temperature enhancement and crossover therefore originate predominantly from thermal occupation of internal velocity resonances and the differing single-atom and pair coefficients. Mechanical transport adds a correction to this baseline. We analyze these mechanisms in Sec.~\ref{sec:scaling}.

\subsection{Pair transport and force corrections}
\begin{figure}[!t]
\centering
\includegraphics[width=.92\textwidth]{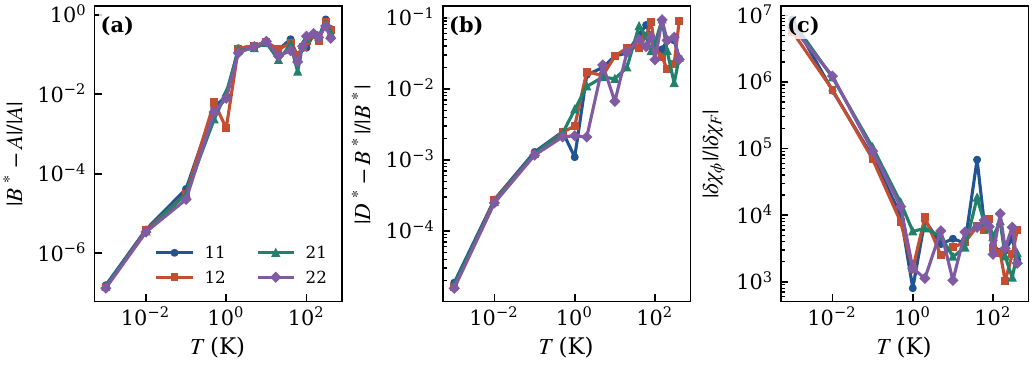}
\caption{Temperature dependence of the dynamical corrections to the nonlocal coefficient: (a) matched ballistic relative to A, (b) phase-corrected $D^*$ relative to matched $B^*$, and (c) interaction-phase contribution to the susceptibility relative to the explicit-force susceptibility correction. Small denominators and finite sampling increase the uncertainty of the last ratio.}
\label{fig:corrections}
\end{figure}
The curves in Fig.~\ref{fig:thermal} often lie close on a logarithmic scale, but their complex differences can be appreciable relative to the nonlocal response. Figure~\ref{fig:corrections} compares $|\delta\chi_{\rm na}|/|\chi_{\nl,A}^{(3)}|$, $|\delta\chi_\phi+\delta\chi_F|/|\chi_{\nl,B^*}^{(3)}|$ and $|\delta\chi_\phi|/|\delta\chi_F|$. In the baseline scan the first two ratios reach about 76\% and 9.5\%, respectively. By contrast, $|\chi_{D^*}^{(3)}-\chi_A^{(3)}|/|\chi_A^{(3)}|$ remains below $0.33\%$, largely because of local dominance at higher temperatures.

At 300 K in channel 11, the adiabatic pair and local coefficients are $5.284\times10^{-9}-7.222\times10^{-10}\ii$ and $2.463\times10^{-7}-5.486\times10^{-6}\ii$, respectively, in SI units. The nonadiabatic, interaction-phase and direct-force corrections have magnitudes of order $4\times10^{-9}$, $10^{-10}$ and $10^{-13}$, respectively. Sampling spread is comparable to the small dynamical corrections, but much smaller than the local--nonlocal separation. Appendix~\ref{app:complex} gives the complex coefficients.

\begin{figure}[!t]
\centering
\includegraphics[width=\textwidth]{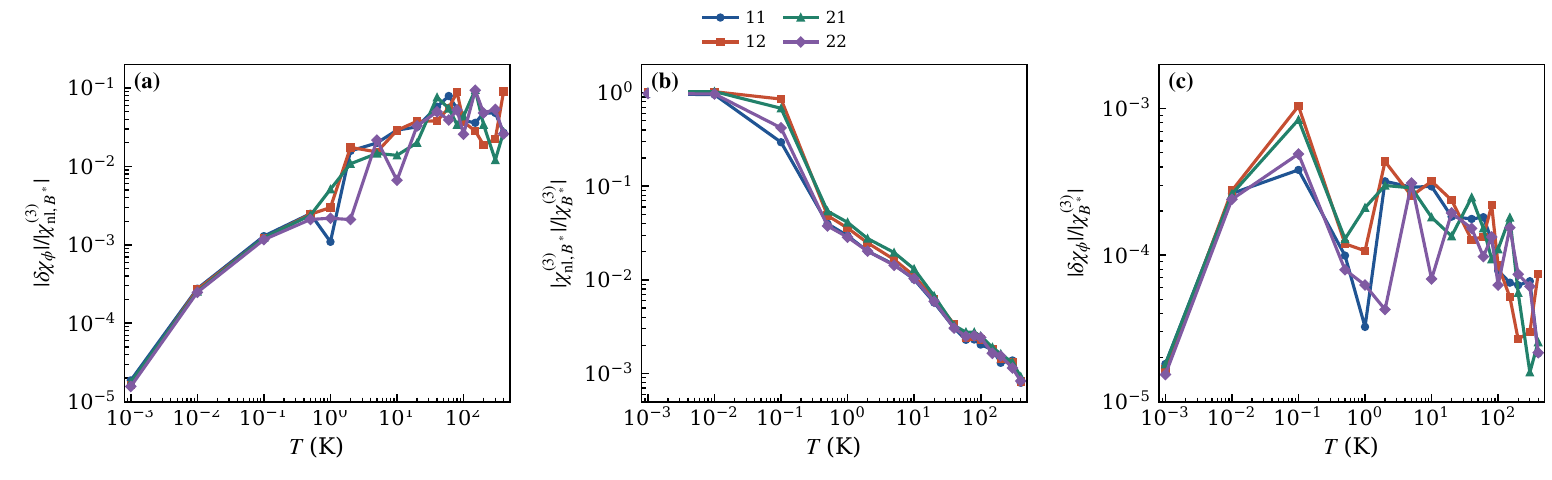}
\caption{Temperature dependence of the interaction-phase contribution and nonlocal fraction for the four channels. (a) $|\delta\chi_\phi|/|\chi_{\nl,B^*}^{(3)}|$; (b) $|\chi_{\nl,B^*}^{(3)}|/|\chi_{B^*}^{(3)}|$; (c) $|\delta\chi_\phi|/|\chi_{B^*}^{(3)}|$. Here $\chi_{B^*}^{(3)}=\chi_{\loc}^{(3)}+\chi_{\nl,B^*}^{(3)}$. Parameters are those of Fig.~\ref{fig:thermal}.}
\label{fig:complementary}
\end{figure}

Figure~\ref{fig:complementary} connects the temperature-controlled crossover with the force-induced interaction-phase correction. In the millikelvin region the nonlocal response dominates, but the interaction-phase contribution to its Kerr coefficient is relatively small. As the temperature increases, the magnitude of this change relative to the matched ballistic nonlocal coefficient grows overall, reaching the percent level, whereas the nonlocal-to-total magnitude ratio decreases. These trends are complementary: the relative interaction-phase contribution to the total response is the product of the two ratios in panels (a) and (b), namely $|\delta\chi_\phi|/|\chi_{\nl,B^*}^{(3)}|$ and $|\chi_{\nl,B^*}^{(3)}|/|\chi_{B^*}^{(3)}|$. Thus a larger relative change in the nonlocal pair contribution need not translate into a comparable relative change in the total optical nonlinearity.

For channel 11, for example, $|\delta\chi_\phi|/|\chi_{\nl,B^*}^{(3)}|$ increases from about $1.9\times10^{-5}$ at 1 mK to $7.9\times10^{-2}$ at 60 K, while $|\chi_{\nl,B^*}^{(3)}|/|\chi_{B^*}^{(3)}|$ decreases from $0.97$ to $2.3\times10^{-3}$. Across the four channels and the baseline temperature scan, the relative interaction-phase contribution to the total Kerr coefficient stays below about $0.11\%$ [Fig.~\ref{fig:complementary}(c)]. The crossover thus suppresses the optical signature of the force-induced phase correction.

\section{Physical mechanisms and temperature scaling}
\label{sec:scaling}
\subsection{Doppler-selected resonant velocities}
The optical denominator in Eq.~\eqref{eq:c} helps identify the velocity classes that become accessible with heating. Ignoring damping for this estimate, the approximate dressed resonance condition is
\begin{equation}
 |\Omega_c|^2-(\Delta_3-\Delta_j-k_pv)(\Delta_4-\Delta_j-(k_p-k_c)v)=0 .\label{eq:poles}
\end{equation}
With all frequencies divided by $2\pi$, the Doppler slopes are $-1.28205$ and $+0.80128$ MHz per m/s. Equation~\eqref{eq:poles} yields two real velocities, $11.59$ and $63.91$ m/s for $j=1$, and $12.49$ and $63.24$ m/s for $j=2$. Their characteristic thermal scales, defined by $T_r=mv_r^2/k_B$ (so that $\sigma_T=|v_r|$), are approximately $(1.37,41.7)$ K and $(1.59,40.9)$ K, respectively. At $T_r$ the Maxwell density at $v_r$ is maximal; the full thermal response also depends on damping and the complex optical kernels.
\begin{figure}[!t]
\centering
\includegraphics[width=.92\textwidth]{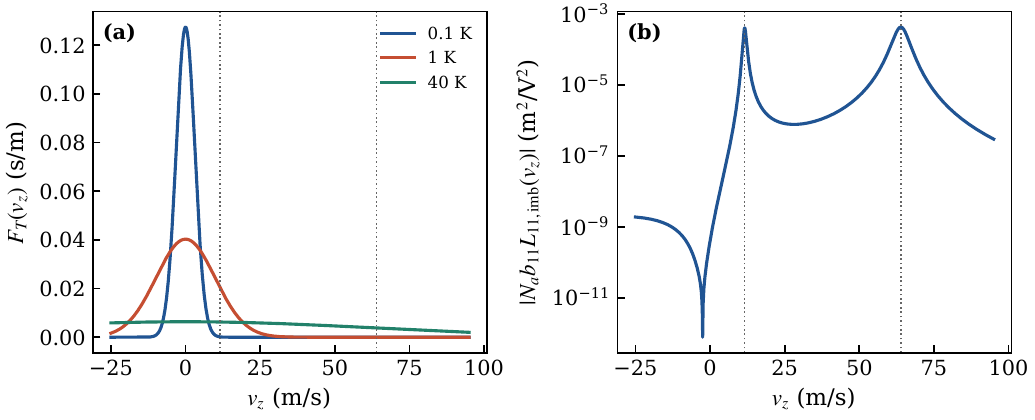}
\caption{Velocity selection in the baseline $11$ channel. (a) One-dimensional Maxwell densities at 0.1, 1 and 40 K. (b) Magnitude of the population-imbalance contribution to the local Kerr kernel, evaluated from the analytic one-atom coefficients, including its local SI prefactor before thermal weighting. Vertical dotted lines mark the two damping-free resonant velocities from Eq.~\eqref{eq:poles}. The optical kernel is sharply peaked near these velocity classes.}
\label{fig:vel}
\end{figure}
Figure~\ref{fig:vel} contrasts the temperature-dependent Gaussian with the velocity-resolved local population kernel. At 0.1 K the one-dimensional rms speed is approximately $3.13$ m/s, so the first resonance is sampled only in the Gaussian tail. At 1 K the rms speed is approximately $9.90$ m/s and the first resonance is substantially occupied. The second velocity class is populated at the scale of tens of kelvin. These estimates explain why low-temperature optical responses can rise by orders of magnitude as the velocity distribution broadens, even when density and all internal parameters are held fixed. They are consistent with the nonlocal enhancement near 1 K and the persistence of a large local response at tens of kelvin. The two-atom kernel also contains correlation resonances.

\begin{figure}[!t]
\centering
\includegraphics[width=.92\textwidth]{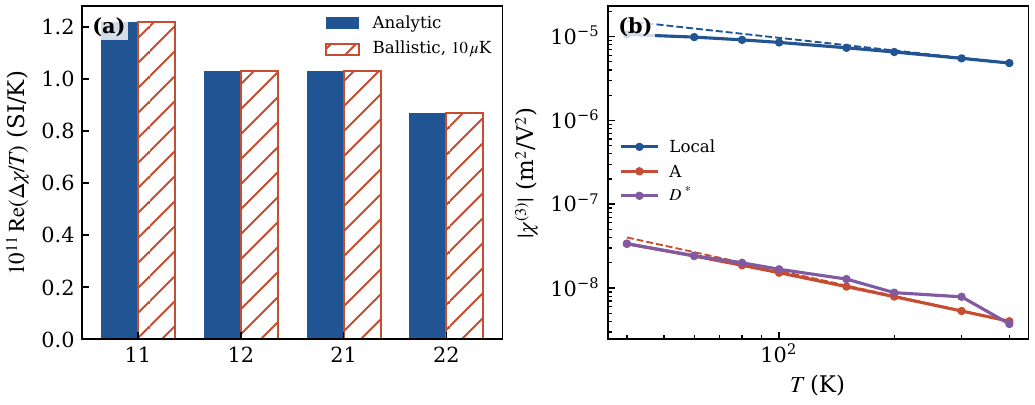}
\caption{Two separate thermal limits. (a) Low-temperature slope of the unclosed ballistic motion correction, real part, from Eq.~\eqref{eq:slope} and the 10 $\mu$K independent calculation. (b) High-temperature local and nonlocal magnitudes for channel 11; dashed reference slopes $-1/2$ (local) and $-1$ (adiabatic pair) are anchored at the 400 K values. The $D^*$ data are shown for comparison.}
\label{fig:scaling}
\end{figure}
\subsection{Ground-state population redistribution}
To identify the source of the enhanced local response, separate the ground-state contribution in Eq.~\eqref{eq:L} using
\begin{equation}
 G_{j;l}=\frac{G_{1;l}+G_{2;l}}{2}+\frac{3-2j}{2}(G_{1;l}-G_{2;l}).
\end{equation}
The first term is fixed by trace conservation; the second represents redistribution between the two ground states. Consequently,
\begin{align}
 L_{jl}&=L_{jl,\rm imb}+L_{jl,\rm pop}+L_{jl,\rm coh},\label{eq:Lsplit}\\
 L_{jl,\rm imb}&=\frac{(3-2j)d_{4j}(G_{1;l}-G_{2;l})}{2D_j},\notag\\
 L_{jl,\rm pop}&=\frac{-d_{4j}(3P_{33;l}+P_{44;l})/2+\Omega_c^*P_{43;l}}{D_j},\notag\\
 L_{jl,\rm coh}&=\frac{d_{4j}\delta_{l,3-j} C_{3-j,j}}{D_j}.\notag
\end{align}
The second contribution includes the remaining populations and excited-state coherence; the third is the ground-state Raman coherence. Using Eqs.~\eqref{eq:c} and \eqref{eq:Gdiff} gives the key term
\begin{equation}
 {L_{jl,\rm imb}=\frac{(3-2j)(2l-3)}{\Gamma_g}c_{3j}\operatorname{Im}c_{3l}}.\label{eq:imb}
\end{equation}
Its thermal contribution is $\chi_{jl,\rm imb}^{(3)}=N_a b_{jl}\int\dd v\,F_T(v)L_{jl,\rm imb}(v)$. Figure~\ref{fig:vel}(b) displays the magnitude of the velocity-resolved coefficient before thermal weighting.

The slow incoherent ground exchange limits the steady population imbalance created by optical excitation and decay. This population mechanism complements the ground-manifold coherence effects studied in Refs.~\cite{Manjappa2014,Liu2020}. This term is large when the first-order absorptive coherence $\operatorname{Im}c_{3l}$ is appreciable. Doppler access to the dressed resonances therefore leads not just to larger excited-state coherences but also to a greatly amplified steady local third-order response. The amplification scales with the inverse ground-state exchange rate as long as the remaining factors in Eq.~\eqref{eq:imb} depend only weakly on $\Gamma_g$. There is no corresponding population-difference pole in the highest-excitation pair source in Appendix~\ref{app:matrix}. This accounts for the much weaker dependence of the nonlocal coefficient on $\Gamma_g$ in the scanned range. It also explains why the ratio of interaction-induced to local response can decrease while the absolute pair response increases.

The weak-field expansion requires the probe-induced population change $|\Omega_l|^2\operatorname{Im}c_{3l}/\Gamma_g$ to be small compared with the reference populations. At strictly zero exchange the zero-probe state need not be unique, and the weak-field and $\Gamma_g\to0$ limits need not commute.

\subsection{Low-temperature nonadiabatic motion}
The force-free ballistic model B describes finite correlation buildup during relative motion. At fixed Doppler labels let $M(R)=M_0-V(R)\Pj$ and $G=M^{-1}$. The equation $(M+\ii D_0)z_B=B$ admits the ordered low-speed expansion
\begin{equation}
 z_B\sim\sum_{n\ge0}z_n,\quad z_0=z_A=GB,\quad z_{n+1}=-\ii GD_0z_n.\label{eq:motion_series}
\end{equation}
 Each $D_0$ reverses spatial parity; $z_A$ and $V$ are even under $\bR\to-\bR$. All odd streaming orders therefore integrate to zero, although they contribute to the next even order through the recurrence. The leading surviving angular average is
\begin{equation}
 \langle z_2\rangle_{\widehat R}=-\frac{U^2}{3}G\left[(Gz_A')'+\frac{2Gz_A'}{R}\right],\label{eq:z2avg}
\end{equation}
with radial derivatives denoted by primes. Appendix~\ref{app:lowT} gives the derivation and finite-order remainder estimate. For independent Maxwell atoms $\langle U^2\rangle=6k_BT/m$; the first Taylor correction in the Doppler labels is odd under simultaneous velocity reversal and also integrates to zero. Under the stability, regularity and integrability assumptions in the appendix, the difference at the same temperature is
\begin{equation}
\begin{aligned}
 \Delta\chi_{jl,\rm mot}^{(3)}(T)&=\chi_{jl,\nl,B}^{(3)}(T)-\chi_{jl,\nl,A}^{(3)}(T)\\
 &=c_{jl}^{\rm mot}T+O(T^2),\label{eq:lowT}
\end{aligned}
\end{equation}
where the complex coefficient is
\begin{align}
 c_{jl}^{\rm mot}={}&-\frac{8\pi k_B N_a^2b_{jl} K_j(0)}{m}\int_0^\infty R^2\dd R\notag\\
 &\times\left.\left\{M_0G\left[(Gz_A')'+\frac{2Gz_A'}{R}\right]\right\}_{11}\right|_{v_a=v_b=0}.\label{eq:slope}
\end{align}
Thus microscopic streaming corrections linear in $U$ generate a macroscopic leading correction quadratic in $U$, hence linear in $T$. The ordinary low-temperature Doppler expansion is common to A and B and cancels from their difference at leading order. The matched models have a distinct low-speed limit because the switch progressively suppresses ballistic corrections as $U$ decreases, nonuniformly in impact parameter.

Figure~\ref{fig:scaling}(a) compares the analytic slopes with an independent model B calculation at 10 $\mu$K. All four complex slopes agree within about $0.009\%$ at this point.

At fixed internal parameters and Doppler labels, rescale $R=(C/\omega_*)^{1/6}x$ with a fixed internal frequency $\omega_*$. The radial measure scales as $C^{1/2}$, while each streaming derivative introduces $C^{-1/6}$. Thus $\chi_{\nl,A}^{(3)}\propto C^{1/2}$ and $c_{jl}^{\rm mot}\propto C^{1/6}$; the relative leading motion correction scales as $TC^{-1/3}$ when the adiabatic coefficient is nonzero.

\subsection{High-temperature asymptotic behavior}

In the high-temperature regime the physical mechanism differs from the small-speed expansion. The longitudinal Maxwell density is
\begin{equation}
 F_T(v)=\frac{1}{\sqrt{2\pi}\sigma_T}\exp[-v^2/(2\sigma_T^2)].
\end{equation}
For fixed $v$ and fixed internal parameters, $\sqrt T F_T(v)\to\sqrt{m/(2\pi k_B)}$. If the complex local kernel $L_{jl}$ is absolutely integrable and its integral is nonzero, dominated convergence implies
\begin{equation}
 \chi_{jl,\loc}^{(3)}\sim N_a b_{jl}\sqrt{\frac{m}{2\pi k_B T}}\int L_{jl}(v)\dd v .\label{eq:highL}
\end{equation}
Under the analogous absolute-integrability and nonzero-integral assumptions for the adiabatic pair integrand in Eq.~\eqref{eq:Athermal}, the two independent longitudinal Maxwell densities each contribute $T^{-1/2}$. In particular,
\begin{align}
 \chi_{jl,\nl,A}^{(3)}\sim{}&-\frac{2\pi^2 N_a^2 b_{jl}\sqrt C}{3}\frac{m}{2\pi k_BT}\notag\\
 &\times\int_{\mathbb R^2}\dd v_a\dd v_b\,K_j(v_a)e_X^{\mathsf T}(-M_e)^{-1/2}B_e.\label{eq:highG}
\end{align}

At fixed density the local and adiabatic nonlocal magnitudes therefore scale as $T^{-1/2}$ and $T^{-1}$, respectively, giving $\mathcal R_A\propto T^{-1/2}$. For $D^*$ the transverse relative speed and dynamical correlations add temperature dependence.

Log-linear fits over 100--400 K give positive decay exponents of 0.405--0.413 for the local response, 0.960--0.962 for A and 0.992--1.121 for $D^*$. Figure~\ref{fig:scaling}(b) compares these finite-temperature trends with the asymptotic slopes.

Combining the high-temperature adiabatic result with Eq.~\eqref{eq:imb} in a regime dominated by population imbalance and weak rate dependence of the remaining kernels yields a joint scaling
\begin{equation}
 \mathcal R_{jl,A}\sim \mathcal C_{jl}\frac{N_a\Gamma_g}{\sqrt T} ,\label{eq:joint}
\end{equation}
Here $\mathcal C_{jl}$ depends on the fixed optical parameters, interaction and units.

\section{Controllable crossover of optical nonlinearities}
\label{sec:control}
\begin{figure}[!t]
\centering
\includegraphics[width=.775\textwidth]{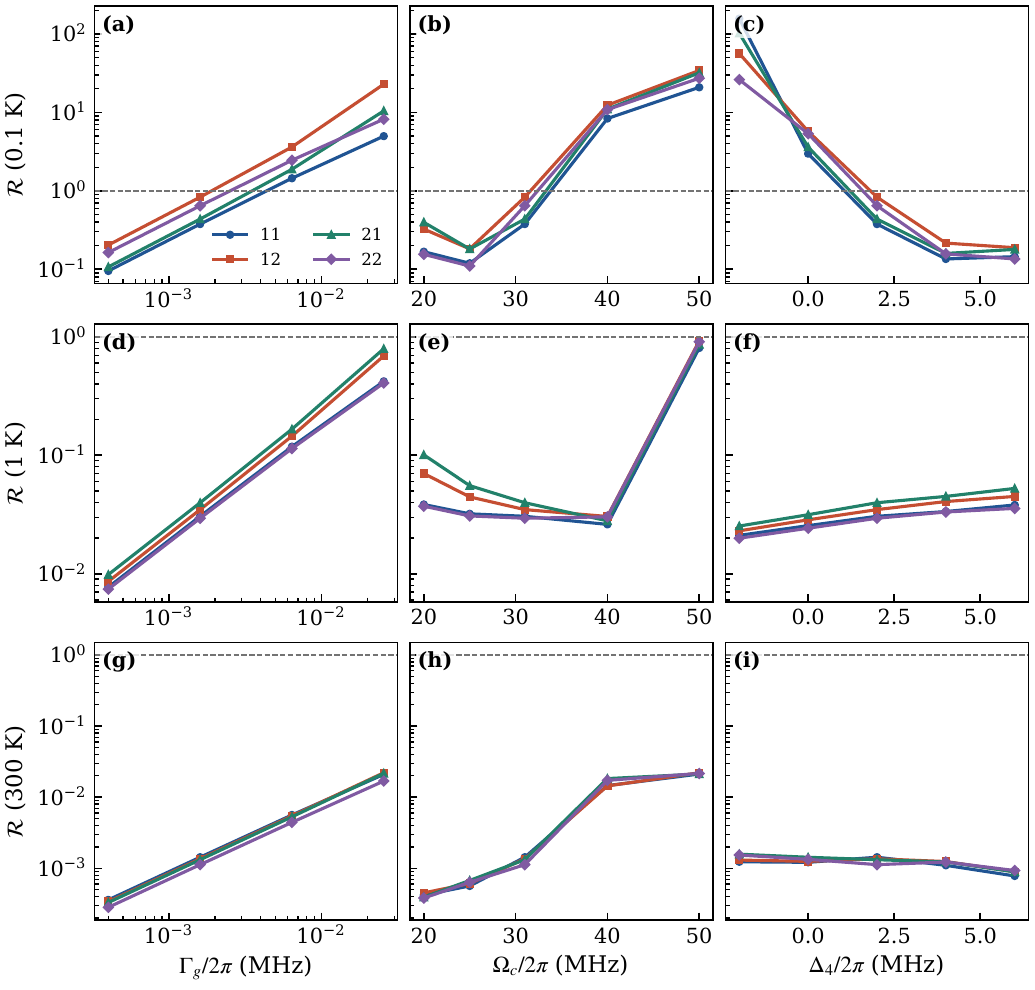}
\caption{Optical and relaxation control of the nonlocal-to-local magnitude ratio. Columns: ground-state exchange rate, control Rabi frequency, and two-photon detuning of channel 1. Rows: 0.1, 1 and 300 K. Channel labels refer to the root and intensity indices $jl$. Dashed horizontal lines mark equality of the local and nonlocal magnitudes; the plotted curves join the calculated points.}
\label{fig:control}
\end{figure}

To examine control of the crossover, we vary one physical parameter at a time, leaving the other parameters at the values in Table~\ref{tab:parameters}. The scans are performed at $T=0.1$, 1 and 300 K, representing the vicinity of the baseline crossover, the finite-temperature nonlocal maximum, and room temperature. The scanned values are $\Gamma_g/(2\pi)=0.0004,0.0016,0.0064,0.0256$ MHz; $\Omega_c/(2\pi)=20,25,31,40,50$ MHz; and $\Delta_4/(2\pi)=-2,0,2,4,6$ MHz. Figure~\ref{fig:control} presents all four ratios for the three scans.

\subsection{Ground-state exchange}
\begin{figure}[!t]
\centering
\includegraphics[width=.86\textwidth]{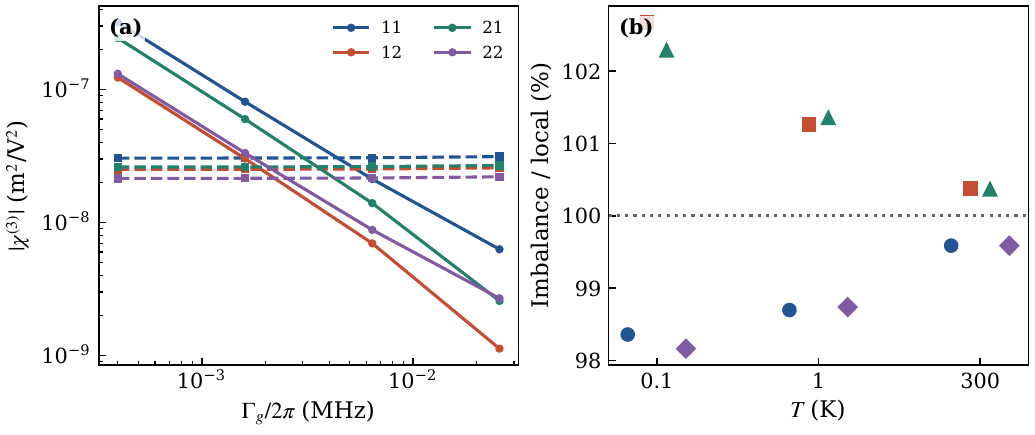}
\caption{Population redistribution and ground-state exchange. (a) Local (solid, circles) and nonlocal $D^*$ (dashed, squares) magnitudes at 0.1 K for all four channels. (b) Magnitude of the imbalance contribution divided by the full local magnitude at the baseline exchange rate. Values above 100\% arise from partial cancellation among the complex source contributions.}
\label{fig:relax}
\end{figure}
Figure~\ref{fig:relax}(a) compares the local and nonlocal magnitudes as a function of $\Gamma_g$ at 0.1 K. The local response follows the inverse-rate trend in Eq.~\eqref{eq:imb}. For channel 11, increasing the rate by a factor of 64 suppresses the local magnitude from $3.202\times10^{-7}$ to $6.292\times10^{-9}\ \mathrm{m}^2/\mathrm{V}^2$, a factor of 50.9, while the nonlocal magnitude increases from $3.050\times10^{-8}$ to $3.131\times10^{-8}\ \mathrm{m}^2/\mathrm{V}^2$, only 2.7\%. The corresponding ratio changes from 0.0953 to 4.98. At 300 K, the local suppression factors are 60.8, 67.6, 67.4 and 60.8 for channels 11, 12, 21 and 22. These values are close to the 64-fold change of the rate, consistent with the dominance of population redistribution. At 0.1 K and at 1 K some channels depart more substantially from the simple inverse-rate estimate because the other complex source terms and the rate dependence of the optical denominators are not negligible at the largest rate.

Figure~\ref{fig:relax}(b) gives $|\chi_{\rm imb}^{(3)}|/|\chi_{\loc}^{(3)}|$ for all four channels: $98.16$--$102.68\%$ at 0.1 K, $98.70$--$101.36\%$ at 1 K and $99.59$--$100.38\%$ at 300 K. Together with the inverse-rate trend, these values support population redistribution as the dominant local mechanism. Values above unity reflect partial cancellation among complex contributions.

\subsection{Control Rabi frequency}
Changing the control field shifts the dressed resonant velocities in Eq.~\eqref{eq:poles}, changes the internal response time and modifies both the single-atom and pair kernels. At 0.1 K, the four ratios are all below unity for $\Omega_c/(2\pi)=20,25,31$ MHz, but they are between 8.36 and 12.34 at 40 MHz and between 20.86 and 34.21 at 50 MHz. The control field changes the dominant contribution at fixed density and temperature. For the $11$ channel, increasing the control from 31 to 50 MHz changes the local magnitude from $8.10\times10^{-8}$ to $1.17\times10^{-10}\ \mathrm{m}^2/\mathrm{V}^2$, whereas the pair magnitude decreases from $3.05\times10^{-8}$ to $2.44\times10^{-9}\ \mathrm{m}^2/\mathrm{V}^2$. Thus the stronger relative nonlocal response is accompanied by a smaller absolute nonlocal coefficient. The suppression of the resonantly enhanced single-atom kernel is much greater than that of the pair term.

\subsection{Two-photon detuning}
The two-photon detuning provides a separate means of changing the relative weight of the two contributions. In the notation of Eq.~\eqref{eq:doppler}, $\Delta_4$ is the zero-velocity two-photon detuning of channel 1, while channel 2 has the offset $-\Delta_2$. At 0.1 K the four ratios are 26.2--156.7 for $\Delta_4/(2\pi)=-2$ MHz, 2.98--5.73 at zero detuning, 0.377--0.831 at the baseline 2 MHz, and 0.135--0.216 at 4 MHz. At 6 MHz they are 0.135--0.189. As in the control-field scan, the relative and absolute pair responses follow different trends. In channel 11, the absolute pair coefficient at $-2$ MHz is about $4.44\times10^{-9}\ \mathrm{m}^2/\mathrm{V}^2$, smaller than at 2 MHz; the large ratio arises because the local coefficient is particularly small. Shifting the dressed resonances away from the populated velocity interval reduces resonant optical pumping and changes the optical response denominators; the pair and single-atom terms respond differently. Figure~\ref{fig:control} shows the corresponding temperature dependence.

The dynamical corrections can be enhanced by optical tuning. Across the parameter scans, the estimated nonadiabatic and force-induced changes reach 1.57 and 0.106 relative to the adiabatic and matched ballistic pair coefficients, respectively. The largest estimated total change between A and $D^*$ is 4.9\%, partly reflecting cancellation of the complex local and nonlocal contributions. The median ratio $|\delta\chi_\phi|/|\delta\chi_F|$ is $7.4\times10^3$. These estimates are subject to sampling spread and small denominators.

\section{Discussion and conclusions}
\label{sec:conclusion}

The present work reveals a separation between microscopic mechanical phase sensitivity and macroscopic optical robustness in thermal Rydberg--EIT media. The pair kinetic equations derived from the leading-gradient Wigner expansion distinguish force-free and half-force transport of the relevant coherences. Even weak mechanical deflection can substantially change the accumulated Rydberg interaction phase along individual characteristics. The phase-corrected ballistic theory retains this contribution in the phase evolution and separates it from free transport and the direct force term in the susceptibility.

The macroscopic consequence of this phase sensitivity is governed by the relative weights of the local and nonlocal optical responses. At the baseline density and optical parameters, the nonlocal Kerr magnitude peaks near 1 K, whereas the crossover to local dominance occurs at tens of millikelvin. Thermal access to dressed resonances accounts for the finite-temperature enhancement, while slow ground-state population redistribution preferentially amplifies the local response. Although the relative interaction-phase correction to the nonlocal coefficient generally increases with temperature, its contribution to the total coefficient is suppressed by the decreasing nonlocal weight. In the matched estimates, the interaction-phase contribution to the total Kerr coefficient stays below about $0.11\%$, and the full dynamical change relative to the adiabatic result stays below $0.33\%$.

The leading correction in the force-free ballistic model is linear in $T$ at low temperatures, while the high-temperature local and adiabatic nonlocal coefficients scale as $T^{-1/2}$ and $T^{-1}$ under the stated conditions. Ground-state exchange, control intensity and detuning modify the relative strengths of the local and nonlocal responses and thereby influence the importance of dynamical pair corrections.

For weak-probe thermal-vapor experiments, these results clarify why a large microscopic interaction-phase correction need not require a mechanically resolved kinetic description of the total Kerr response. When the local response dominates and the estimated dynamical corrections are below the required accuracy, Doppler-averaged adiabatic susceptibilities provide an efficient description of the total nonlinearity. Pair transport and force-induced phase corrections become more relevant when the nonlocal contribution is specifically resolved or when cancellation between the complex local and nonlocal coefficients enhances the relative correction. The quantitative estimates rely on the matched closure and a collisionless, uniform gas; density-dependent relaxation and collisions, including buffer-gas effects \cite{Thaicharoen2024}, may become important in other regimes. The separation of microscopic phase sensitivity from macroscopic optical robustness thus provides a physical basis for choosing the appropriate level of kinetic modeling in thermal Rydberg--EIT experiments.

\section*{Acknowledgements}
This work is supported by the Key Special Project of the National Key Research and Development Program of China (Grant No. 2025YFF0515201), the Joint Fund for Quantum Major Research Plan of the National Natural Science Foundation of China (Grant No. U25D8014), and the Natural Science Foundation of Chongqing (Grant No. CSTB2026NSCQ-GPX1195).

\section*{Data Availability}
The numerical data underlying the results and the associated computational files are retained by the authors.

\section*{Conflict of Interest}
The authors declare that they have no conflict of interest.

\bibliographystyle{scpma}
\bibliography{references}

\appendix
\setcounter{section}{0}
\renewcommand{\thesection}{A\arabic{section}}
\makeatletter
\@addtoreset{equation}{section}
\@addtoreset{figure}{section}
\@addtoreset{table}{section}
\makeatother
\renewcommand{\theequation}{\alph{section}\arabic{equation}}
\renewcommand{\thefigure}{A\arabic{section}.\arabic{figure}}
\renewcommand{\thetable}{A\arabic{section}.\arabic{table}}

\section{Rotating Hamiltonian and leading-gradient Wigner equation}
\label{app:rot}
The optical field in Eq.~\eqref{eq:lab} is the sum of positive-frequency components with phases $\phi_p=k_pz-\omega_pt$ for the two probes and $\phi_c=-k_cz-\omega_ct$ for the control, and their Hermitian conjugates. The dipole terms resonant with these carriers have the form $-\hbar\sum_j\Omega_j\ee^{\ii\phi_p}E_{3j}-\hbar\Omega_c\ee^{\ii\phi_c}E_{43}+\mathrm{H.c.}$; counter-rotating products oscillate at optical frequencies. Neglecting those products constitutes the RWA. Let $U_s=\operatorname{diag}(1,1,\ee^{\ii\phi_p},\ee^{\ii(\phi_p+\phi_c)})$ and transform $\rho_s\to U_s^\dagger\rho_s U_s$. The transformed kinetic energy is
\begin{equation}
 U_s^\dagger\frac{\bp_s^2}{2m}U_s=
 \frac{1}{2m}(\bp_s+\hbar\bk_p E_{33}+\hbar(\bk_p+\bk_c)E_{44})^2 ,
\end{equation}
where here $\bk_c=-k_c\widehat z$. The carrier transformation $H\mapsto U_s^\dagger H U_s-\ii\hbar U_s^\dagger\partial_tU_s$ removes the resonant phases and subtracts the carrier frequencies from the excited energies. The cross terms linear in $\bp_s$ in the transformed kinetic operator yield Eq.~\eqref{eq:doppler}; the diagonal terms quadratic in optical momenta are the recoil shifts. In the leading Doppler approximation we keep the cross terms in the internal energy while dropping these recoil shifts and the associated changes to transport velocity. The dissipators are unchanged by carrier phases in each jump operator because the phase cancels in $J\rho J^\dagger$ and $J^\dagger J$.

For the relative coordinate, suppressing the center-of-mass labels, the Wigner transform of the pair density operator is
\begin{equation}
 W(\bR,\bp)=\frac{1}{(2\pi\hbar)^3}\int\dd^3s\,\ee^{-\ii\bp\cdot\bm s/\hbar}
 \langle\bR+\bm s/2|\rho|\bR-\bm s/2\rangle .
\end{equation}
The ket and bra products with $V(R)\Pi$ involve respectively $V(\bR+\bm s/2)\Pi$ and $V(\bR-\bm s/2)\Pi$. The terms of zeroth order in $\bm s$ produce a commutator; the linear terms give the anticommutator with $\nabla_{\bp}W$ because multiplication by $\bm s$ inside the transform equals $\ii\hbar\nabla_{\bp}$. The relative kinetic energy $p^2/(2\mu)$ gives the exact drift $\bu\cdot\nabla_{\bR}$. These identities yield Eq.~\eqref{eq:wigner}.

\section{One-atom equations and explicit pair blocks}
\label{app:matrix}
The local internal equations, before inclusion of the pair sources, in the frequency convention of Eq.~\eqref{eq:h} are, with $\bar j=3-j$ and $D_s=\partial_t+\bv_s\cdot\nabla_s$,

\begin{align}
 \ii D_s\rho_{jj}+\ii\Gamma_g(\rho_{jj}-\rho_{\bar j\bar j})-\ii\Gamma_3\rho_{33}/2&=\Omega_j\rho_{j3}-\Omega_j^*\rho_{3j},\notag\\
 (\ii D_s+\ii\Gamma_3)\rho_{33}-\ii\Gamma_4\rho_{44}+\Omega_c^*\rho_{43}-\Omega_c\rho_{34}&=\sum_l(\Omega_l^*\rho_{3l}-\Omega_l\rho_{l3}),\notag\\
 (\ii D_s+\ii\Gamma_4)\rho_{44}-\Omega_c^*\rho_{43}+\Omega_c\rho_{34}&=0,\notag\\
 (\ii D_s+d_{21})\rho_{21}&=\Omega_1\rho_{23}-\Omega_2^*\rho_{31},\notag\\
 (\ii D_s+d_{3j})\rho_{3j}+\Omega_c^*\rho_{4j}&=-\Omega_j(\rho_{jj}-\rho_{33})-\Omega_{\bar j}\rho_{\bar j j},\notag\\
 (\ii D_s+d_{4j})\rho_{4j}+\Omega_c\rho_{3j}&=\Omega_j\rho_{43},\notag\\
 (\ii D_s+d_{43})\rho_{43}+\Omega_c(\rho_{33}-\rho_{44})&=\sum_l\Omega_l^*\rho_{4l} .\label{eq:onebody}
\end{align}

In the two optical coherences involving level 4 the interaction hierarchy adds a pair source; the $43$ source first appears at fourth order.  Solving their first- and second-order steady terms gives Eqs.~\eqref{eq:c}--\eqref{eq:Gdiff}. In particular, the $44$ equation gives $\Gamma_4P_{44;l}=2\operatorname{Im}(\Omega_c^*P_{43;l})$, while the sum of the two excited populations gives $\Gamma_3P_{33;l}=2\operatorname{Im}c_{3l}$. Subtracting the two ground-state equations at order $|\Omega_l|^2$ gives $2\Gamma_g(G_{1;l}-G_{2;l})=2(\delta_{l2}-\delta_{l1})\operatorname{Im}c_{3l}$; the equal spontaneous decay branching contributions cancel. The sum of all populations has no correction, yielding the trace relation in the main text.

The order-two and order-three projected equations have the form
\begin{align}
 [\ii D_0+\ii\lambda P_YD_F+M_Y-VP_Y]Y&=B_Y f_0,\notag\\
 [\ii D_0+\ii\lambda P_XD_F+M_X-VP_X]X&=B_X f_0+K_{XY}Y,\notag
\end{align}
where $P_Y$ and $P_X$ are the diagonal restrictions of $\Pj$ to the four $Y$ and eight $X$ entries in Eq.~\eqref{eq:order}. The source on the right of the first equation arises from the probe acting on the first-order single-atom coherence and an unexcited partner. In the second equation, driving the partner bra from the $Y$ block yields the $K_{XY}Y$ term, while the other probe couplings act on lower-order one-atom coefficients. The matrices in Eq.~\eqref{eq:C} are constructed as follows. Let $a_3=d_{a,3j}$, $a_4=d_{a,4j}$, $b_3=d_{b,3l}$, $b_4=d_{b,4l}$, $d=d_{b,43}$, and $O=\Omega_c$. The second-order block and its source are
\begin{equation}
 M_Y=\begin{pmatrix}
 a_4+b_4&O&O&0\\
 O^*&a_4+b_3&0&O\\
 O^*&0&a_3+b_4&O\\
 0&O^*&O^*&a_3+b_3
 \end{pmatrix}.
\end{equation}
\begin{equation}
 B_Y=-\tfrac12\begin{pmatrix}0\\c_{4j}^a\\c_{4l}^b\\c_{3j}^a+c_{3l}^b\end{pmatrix}.
\end{equation}
The homogeneous internal generator for $X$ is the sum of the root optical-coherence generator and the partner excited-state density-block generator. In the partner ordering $(33,43,44,34)$ let
\begin{equation}
 B_b=\begin{pmatrix}
 \ii\Gamma_3&O^*&-\ii\Gamma_4&-O\\
 O&d&-O&0\\
 0&-O^*&\ii\Gamma_4&O\\
 -O^*&0&O^*&-d^*
 \end{pmatrix} .
\end{equation}
The third-order internal matrix is $M_X=A_j^a\otimes I_4+I_2\otimes B_b$. The lower-left block is $-K_{XY}$, where the only nonzero entries are
\begin{equation}
 (K_{XY})_{14}=(K_{XY})_{23}=(K_{XY})_{52}=(K_{XY})_{61}=1 .
\end{equation}
Consequently
\begin{equation}
 M_0=\begin{pmatrix}M_Y&0\\-K_{XY}&M_X\end{pmatrix},\quad B=\begin{pmatrix}B_Y\\B_X\end{pmatrix},\label{eq:M0}
\end{equation}
with source components in the order of Eq.~\eqref{eq:order},
\begin{equation}
 (B_X)^{\alpha,\beta\gamma}=-\tfrac12\delta_{\alpha3}P^b_{\beta\gamma;l}-\delta_{\beta3}c^a_{\alpha j}(c^b_{\gamma l})^* .\label{eq:BX}
\end{equation}
 In the independent-pair limit the factorized state $z_\infty$ satisfies $M_0z_\infty=B$.

The reduced pair equation before projection has the generator $\mathcal L_a+\mathcal L_b+\mathcal L_{ab}$ and the source $\sum_{c\ne a,b}\tr_c[(\mathcal L_{ac}+\mathcal L_{bc})\rho_{abc}]$ for reduced matrices of individually labeled atoms. Write each probe as $s\Omega_j$ and expand in the real ordering parameter $s$. The zero-probe Hamiltonian preserves the excitation degree; spontaneous decay can lower it by two, and the probe commutator changes it by one. Induction in $s$ bounds the degree at order $n$ by $n$, assuming an initially empty excited manifold and the stationary zero-probe state. The interaction commutator and mechanical derivative preserve the degree. Consider now the three-atom source for the order-two $Y$ sector. Any third-atom interaction must be accompanied by the excited-state projection of that atom, which raises the excitation degree from two to at least four. Thus the projection is absent at order two. The analogous degree for the order-three $X$ block is at least five. The third-order one-atom source selects $X^{4,44}$ because the partial trace of the partner potential projector selects its Rydberg population index on both sides. The ket and bra projector weights in the mechanical term sum instead of subtracting, but the degree count is unchanged. At these orders the factorized lower-order sources follow from the independent mechanical zeroth-order state.

\section{Derivation of the third-order susceptibilities}
\label{app:susceptibility}
Start from the reduced equation \eqref{eq:reduced} and use the normalized one- and two-atom phase-space matrices. The interaction part of the root equation is obtained by integrating the pair interaction generator over $\bR,\bp_b$ and tracing the partner internal indices. In the individual momenta, $\nabla_{\bp}=\nabla_{\bp_a}-\nabla_{\bp_b}$ at fixed center-of-mass momentum. The trace of $[\Pi,W]$ in the $4j$ coherence selects $X^{4,44}$ at third order; the anticommutator selects the same component with half the force. The partner momentum divergence has zero integral if its surface term vanishes. The root derivative remains. Thus the interaction source, after factoring out $\Omega_j|\Omega_l|^2$ and in the $\ii\partial_t$ convention, is
\begin{equation}
 N_a\int\dd^3R\dd^3p_b\left[V Z_{11}-\frac{\ii\lambda}{2}\bF\cdot\nabla_{\bp_a}Z_{11}\right]
\end{equation}
in the $4j$ equation only.

For the local coefficient, the two-component steady equation has matrix $A_j$ and right-hand side $[-(G_{j;l}-P_{33;l})-\delta_{l,3-j}C_{3-j,j},\ P_{43;l}]^{\mathsf T}$. Its inverse is
\begin{equation}
 A_j^{-1}=\frac{1}{D_j}\begin{pmatrix}-d_{4j}&\Omega_c^*\\\Omega_c&-d_{3j}\end{pmatrix}.
\end{equation}
The first component gives Eq.~\eqref{eq:L}. The upper off-diagonal element $K_j$ multiplies the interaction source in the $4j$ equation. The polarization density $N_a\wp_j^*\rho_{3j}$ gives the factor $b_{jl}$ after substitution of the Rabi frequencies; the ordered partner trace supplies the second density factor. In the momentum integral, $\bF$ is independent of momentum, so
\begin{align}
 &-\int\dd^3p_a\, K_j\bF\cdot\nabla_{\bp_a}Z_{11}\notag\\
 &\qquad=\int\dd^3p_a\,Z_{11}\bF\cdot\nabla_{\bp_a}K_j.
\end{align}
This establishes Eq.~\eqref{eq:susceptibility}. The derivative is $\partial_{p_{az}}K_j=K_j'/m$. The momentum distributions are normalized in their own measure; the change $\bp_a=m\bv_a$, $\bp_b=m\bv_b$ cancels the factors of $m^{-3}$ in each Maxwell density.

\section{Characteristic coordinates and the scalar phase}
\label{app:phase}
For $\ell>0$, let $\varphi$ denote the polar angle of $\bR$ in its collision plane, and $\alpha=\varphi-\theta$. Differentiating $U^2=w^2+\ell^2/R^2$ and $\theta=\arctan(Rw/\ell)$ along the characteristic gives
\begin{align}
 \dot U&=3\lambda a_m\sin\theta/R^7,\notag\\
 \dot\theta&=\frac{\ell}{R^2}+\frac{3\lambda a_m\cos^2\theta}{\ell R^6},\notag\\
 \dot\alpha&=-\frac{3\lambda a_m\cos^2\theta}{\ell R^6}.
\end{align}
The terms independent of $\lambda$ define $D_0$ and the coefficients of $\lambda$ define $D_F$, giving the full operator $D_F=a_U\partial_U+g_F\partial_\theta-g_F\partial_\alpha$ at fixed $\ell$ and plane orientation. The scalar phase has no $\alpha$ dependence, and the reduced form in Eq.~\eqref{eq:DF} suffices for it. Energy conservation at a past angle $\vartheta$ gives Eq.~\eqref{eq:q}; integrating $V/(g_0+\lambda g_F)$ along the incoming characteristic gives Eq.~\eqref{eq:exactpsi}.

At a fixed current point Eq.~\eqref{eq:qexp} gives

\begin{equation}
 \frac{q(\vartheta)^2}{1+3\lambda a_m q(\vartheta)^2\cos^6\vartheta/\ell^6}
 =U^4+\frac{\lambda a_m U^8}{\ell^6}\big(2\cos^6\theta-5\cos^6\vartheta\big)+O(\lambda^2).
\end{equation}

Inserting this into the phase integral, with $\kappa=CU^4/\ell^5$ and $\varepsilon=3a_m U^4/\ell^6$, gives Eq.~\eqref{eq:psi1}. In the outgoing limit $h(\pi/2)=3\pi/8$ and $I_{10}(\pi/2)=63\pi/256$, giving Eq.~\eqref{eq:eta}. On a reference free ray, $D_0\psi_1=g_0\partial_\theta\psi_1$ at constant $U,\ell$, so
\begin{equation}
 D_0\psi_1=-g_0\varepsilon\kappa[4\sin\theta\cos^5\theta\,h+\cos^{10}\theta].
\end{equation}
Using $g_0\kappa\cos^4\theta=V$ yields Eq.~\eqref{eq:VD}. The phase-residual identity $D_0\psi_1=-D_F\psi_0$ follows directly from the first-order expansion of Eq.~\eqref{eq:psi}.

The residual of the approximation can be evaluated explicitly. For the solution $Z_D=E_\lambda Y_D$ of Eq.~\eqref{eq:D}, with $E_\lambda$ evaluated using the truncated phase, the residual is $\mathcal E_D=[\ii D_0+\ii\lambda\Pj D_F+M_0-V\Pj]Z_D-S$. Direct substitution gives
\begin{equation}
 \mathcal E_D=E_\lambda\left[\ii\lambda\Pj D_FY_D+\lambda^2 (D_F\psi_1)\Pj Y_D\right].\label{eq:residual}
\end{equation}
Equation~\eqref{eq:residual} separates the omitted envelope transport (including Maxwell and Doppler feedback) from the higher-order phase rate. Small scalar-phase parameters do not bound the envelope derivative, particularly near sharp resonances.

\section{Analytic adiabatic integrals}
\label{app:radial}
In the $h,q$ ordering, the A equation is $M_{qh}(z_A)_h+M_{qq}(z_A)_q=B_q$ and $(M_{hh}-VI_3)(z_A)_h+M_{hq}(z_A)_q=B_h$. Eliminating $(z_A)_q=M_{qq}^{-1}[B_q-M_{qh}(z_A)_h]$ gives Eq.~\eqref{eq:Schur}, provided $M_{qq}$ is invertible. For the target $e_X^{\mathsf T}(M_e-C/R^6)^{-1}B_e$, set $y=R^3$. Then
\begin{align}
 &4\pi\int_0^\infty R^2\dd R\,\frac{C}{R^6}(M_e-C/R^6)^{-1}\notag\\
 &\quad=\frac{4\pi C}{3}\int_0^\infty\dd y\,(y^2 M_e-CI)^{-1}\notag\\
 &\quad=-\frac{2\pi^2\sqrt C}{3}(-M_e)^{-1/2}.
\end{align}
For a scalar eigenvalue the last equality is the elementary integral of $(1+x^2)^{-1}$ continued to the domain in which $-M_e$ avoids the branch cut. The matrix identity follows by the holomorphic functional calculus on that domain and includes nondiagonalizable matrices.

\section{Thermal integration measure}
\label{app:thermal}
Write the transverse velocities as $\bv_{a\perp}=\bv_{c\perp}+\bu_\perp/2$ and $\bv_{b\perp}=\bv_{c\perp}-\bu_\perp/2$. The transformation has unit absolute Jacobian in each transverse Cartesian direction. The product of the two transverse Maxwell densities separates into
\begin{align}
 &\frac{m}{\pi k_BT}\exp\left[-\frac{m|\bv_{c\perp}|^2}{k_BT}\right]\notag\\
 &\qquad\times\frac{\mu}{2\pi k_BT}\exp\left[-\frac{\mu|\bu_\perp|^2}{2k_BT}\right].
\end{align}
The first factor integrates to unity. With $\dd^2u_\perp=r\dd r\dd\phi$, the azimuth $\phi$ about the optical axis integrates to $2\pi$ after expressing the position integral in the rotating frame about $\bu$. The remaining normalized speed density is $f_\perp(r)=\mu r\exp[-\mu r^2/(2k_BT)]/(k_BT)$.

At fixed nonzero $\bu$, the mapping $\bR\mapsto(\bm b,t)$ is specified by $t=\bR\cdot\bu/U^2$ and $\bm b=\bR-\bu t$. The component along the ray is $Ut$ and the transverse area element is $b\dd b\dd\zeta$. Thus $\dd^3R=Ub\dd b\dd\zeta\dd t$. For the ballistic models, $R$ and $z$ are independent of $\zeta$. The pair of azimuths $\zeta$ and $\zeta+\pi$ have opposite $b_z$, giving $\int_0^{2\pi}R_z\dd\zeta=2\pi(v_a-v_b)t$. With $\nabla_{\bp_a}K_j=\hat z K'_j(v_a)/m$ and $\bF=6\hbar C\bR/R^8$, this proves Eqs.~\eqref{eq:measure} and \eqref{eq:thermal}. For the A part, the explicit force integral vanishes since $R(t)$ and $z_A(t)$ are even and $t/R^8$ is odd. This remains true with the ray-constant factor $1-\mathcal W$.

\section{Ballistic low-temperature expansion and connected integral}
\label{app:lowT}

For the force-free equation, write $\delta z=z_B-z_\infty$. Then
\begin{equation}
 V\Pj z_B=\ii\bu\cdot\nabla_{\bR}\delta z+M_0\delta z .\label{eq:flux}
\end{equation}
For each fixed velocity pair, integration over a spherical shell and projection onto component 11 give the connected integral $\int\dd^3R\,e_{11}^{\mathsf T}M_0\delta z$ when the inner and outer fluxes vanish. Local boundedness and sufficient decay of $\delta z$ ensure the flux condition; absolute convergence of the original potential-weighted integral additionally requires short-range control. We use this connected representation for the signed shell limit.

At fixed Doppler labels, $G'=G\Pj GV'$ and $z_A'=G\Pj z_A V'$, with $V'=-6V/R$. Writing $u_r=\bu\cdot\widehat{\bR}$, we have $D_0u_r=(U^2-u_r^2)/R$. The recurrence in Eq.~\eqref{eq:motion_series} gives
\begin{equation}
 z_2=-G\left[u_r^2(Gz_A')'+\frac{U^2-u_r^2}{R}Gz_A'\right].\label{eq:z2}
\end{equation}
The angular means $\langle u_r\rangle_{\widehat R}=0$ and $\langle u_r^2\rangle_{\widehat R}=U^2/3$ yield Eq.~\eqref{eq:z2avg}. The residual of $\sum_{k=0}^n z_k$ is $\ii D_0z_n$. For a retarded propagator bounded by $C_1\exp[-g(t-t')]$ with $g>0$, Duhamel's formula and translation invariance of the spatial measure imply $\|z_B-\sum_{k=0}^n z_k\|_{L^1(\bR)}\le(C_1/g)\|D_0z_n\|_{L^1(\bR)}$.
The expansion is integrated under uniform retarded stability, short-range regularity, integrable radial derivatives, vanishing boundary fluxes and weighted or connected optical remainder integrability. We also assume twice differentiable velocity-dependent coefficients near zero and polynomial bounds in the thermal tails. Under these conditions the remainder through order $n$ is $O(U^{n+1})$; odd orders vanish by spatial parity, giving an integrated $O(U^4)$ remainder for $n=3$. Using $V e_{11}^{\mathsf T}G=e_{11}^{\mathsf T}M_0G-e_{11}^{\mathsf T}$ in Eq.~\eqref{eq:z2avg}, the difference is the vanishing boundary term $[R^2Gz_A']_0^\infty$. Maxwell averaging gives $\langle U^2\rangle=6k_BT/m$, and the first velocity Taylor term vanishes by simultaneous reversal. This yields Eq.~\eqref{eq:slope} with remainder $O(T^2)$.

\section{Complex Kerr coefficients}
\label{app:complex}

Table~\ref{tab:room} lists the local and total complex susceptibilities of A, $B^*$ and $D^*$ at 300 K, complementing the magnitude plots.

\begin{table}[H]
\centering
\caption{Representative full complex Kerr coefficients at 300 K, in units of $10^{-6}\ \mathrm{m}^2/\mathrm{V}^2$. Digits are rounded for comparison; the small model differences have sampling uncertainty.}
\label{tab:room}

\begin{tabular}{lllll}
\toprule
$jl$&Local&Full A&Full $B^*$&Full $D^*$\\
\midrule
11&$0.246328-5.485916\ii$&$0.251612-5.486638\ii$&$0.252231-5.490661\ii$&$0.252595-5.490684\ii$\\
12&$-1.145876+5.143098\ii$&$-1.140484+5.142363\ii$&$-1.140281+5.138838\ii$&$-1.140207+5.138700\ii$\\
21&$0.637190+5.136801\ii$&$0.642851+5.135992\ii$&$0.642545+5.132613\ii$&$0.642535+5.132531\ii$\\
22&$0.266830-5.596154\ii$&$0.272607-5.596978\ii$&$0.271990-5.599969\ii$&$0.271705-5.600160\ii$\\
\bottomrule
\end{tabular}
\end{table}

The self- and cross-Kerr imaginary parts have different signs at elevated temperatures in this steady-state population-exchange model; total absorption also depends on the linear susceptibility.

\begin{figure}[H]
\centering
\includegraphics[width=.62\textwidth]{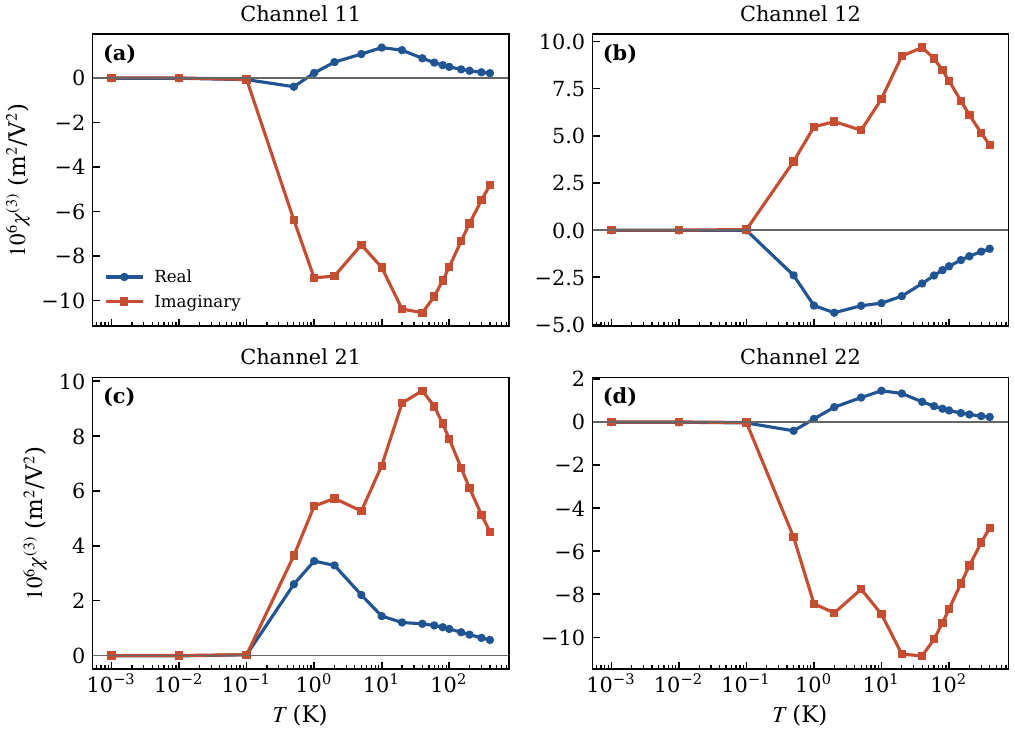}
\caption{Real and imaginary parts of the total $D^*$ Kerr coefficients in the baseline temperature scan. The four channels are those in Fig.~\ref{fig:thermal}. The imaginary parts describe the cubic contribution to absorption.}
\label{fig:complex}
\end{figure}

\end{document}